\pdfoutput=1
\documentclass[%
twocolumn,
superscriptaddress,
nofootinbib,
 amsmath,amssymb,
 aps, prd
]{revtex4-2}

\usepackage[dvipsnames]{xcolor}
\usepackage[normalem]{ulem} 
\usepackage{lipsum} 
\usepackage{soul}
\usepackage{ulem}

\usepackage{mathtools}
\usepackage{placeins}
\usepackage{booktabs}
\usepackage{graphicx}
\usepackage{amsmath}
\usepackage{mathrsfs}
\usepackage{siunitx}
\usepackage{hyperref}
\usepackage{subcaption}
\usepackage{orcidlink}
\usepackage{ragged2e}
\makeatletter
\long\def\@makecaption#1#2{%
  \par
  \vskip\abovecaptionskip
  \begingroup
    \small
    \justifying
    \setlength{\parindent}{0pt}%
    #1:\enspace #2\par
  \endgroup
  \vskip\belowcaptionskip
}
\makeatother

\DeclareSymbolFont{cmletters}{OML}{cmm}{m}{it}
\DeclareMathSymbol{v}{\mathalpha}{cmletters}{"76}

\begin{document}

\title{Long, high-accuracy SpEC waveforms for black hole-neutron star binaries across mass ratio and tidal deformability}

	\author{Tia Martineau\,\orcidlink{0000-0002-1025-8318}}
        \email{tmartineau1@une.edu}
        \affiliation{School of Molecular and Physical Sciences, University of New England, 11 Hills Beach Road, Biddeford, ME 04005, USA}
        \affiliation{Department of Physics and Astronomy, University of New Hampshire, 9 Library Way, Durham, NH 03824, USA}

        \author{Francois Foucart\,\orcidlink{0000-0003-4617-4738}}
        \affiliation{Department of Physics and Astronomy, University of New Hampshire, 9 Library Way, Durham, NH 03824, USA}

        \author{Adhrit Ravichandran\,\orcidlink{0000-0002-9589-3168}}
        \affiliation{Department of Mathematics, Center for Scientific Computing and Data Science Research, University of Massachusetts, Dartmouth, MA 02747, USA}

        \author{Vijay Varma\,\orcidlink{0000-0002-9994-1761}}
        \affiliation{Department of Mathematics, Center for Scientific Computing and Data Science Research, University of Massachusetts, Dartmouth, MA 02747, USA}

        \author{Scott E. Field\,\orcidlink{0000-0002-6037-3277}}
        \affiliation{Department of Mathematics, Center for Scientific Computing and Data Science Research, University of Massachusetts, Dartmouth, MA 02747, USA}

        \author{Mark A. Scheel\,\orcidlink{0000-0001-6656-9134}}
        \affiliation{TAPIR, Walter Burke Institute for Theoretical Physics, MC 350-17, California Institute of Technology, Pasadena, California 91125, USA}

        \author{Matthew D. Duez\,\orcidlink{0000-0002-0050-1783}}
        \affiliation{Department of Physics \& Astronomy, Washington State University, Pullman, Washington 99164, USA}

        \author{Lawrence E. Kidder\,\orcidlink{0000-0001-5392-7342}}
        \affiliation{Cornell Center for Astrophysics and Planetary Science, Cornell University, Ithaca, New York, 14853, USA}

        \author{Harald P. Pfeiffer\,\orcidlink{0000-0001-9288-519X}}
        \affiliation{Max Planck Institute for Gravitational Physics (Albert Einstein Institute), D-14467 Potsdam, Germany}

\begin{abstract}
Black hole--neutron star (BHNS) mergers provide a unique setting in which to study strong-field gravity, dense nuclear matter, and the transition between purely gravitational-wave sources and multimessenger systems. Accurate waveform models for these binaries remain limited by sparse numerical-relativity coverage of the BHNS parameter space with simulations that are both sufficiently long and accurate to capture tidal effects and disruption through the late inspiral and merger. We address a part of this gap with fifteen new BHNS simulations performed with the Spectral Einstein Code (SpEC). The simulations were selected to provide targeted coverage of non-spinning, non-eccentric BHNS systems in and around the tidal-disruption regime, spanning mass ratios $q=2.5$ to $q=5.0$ and neutron star tidal deformabilities $\Lambda_2=505$ to $\Lambda_2=2552$, with a fixed spectral gamma-law equation of state. We extract gravitational-wave strain using the Regge--Wheeler--Zerilli formalism and extrapolate the waveforms to future null infinity. We quantify the dominant numerical uncertainties, including finite-resolution error, extrapolation error, and a conservative estimate of the phase error associated with mass loss through the outer boundary. For the multiresolution configurations examined, the estimated phase uncertainty is typically below $0.1$ rad during inspiral and remains below approximately $0.4$ rad near merger for the dominant $(2,2)$ mode. We then compare the numerical waveforms to four semi-analytical models: \texttt{\detokenize{IMRPhenomNSBH}}, \texttt{\detokenize{IMRPhenomPv2_NRTidalv2}}, \texttt{\detokenize{SEOBNRv4_ROM_NRTidalv2_NSBH}}, and \texttt{TEOBResumS-Dal\'i}. Within the non-spinning BHNS parameter space studied here, and in the dominant-mode comparison, \texttt{\detokenize{IMRPhenomNSBH}} gives the most consistent agreement with the numerical waveforms, while the other models show larger residuals near merger, where tidal effects become important. These results provide new benchmarks for assessing BHNS waveform models and contribute a publicly available set of numerical waveforms for future model calibration, validation, and surrogate construction.

\end{abstract}

\maketitle

\section{Introduction}

Gravitational wave observations of compact binary systems offer direct insight into strong-field gravity, the properties of dense nuclear matter, and the astrophysical origins of black holes and neutron stars~\cite{abbottGW170817ObservationGravitational2017,abbottObservationGravitationalWaves2021}. Among these systems, black hole-neutron star (BHNS) binaries are of high scientific value. In addition to strong gravitational wave emission, BHNS binary mergers can also produce electromagnetic counterparts, either through tidal disruption~\cite{tanakaRADIOACTIVELYPOWEREDEMISSION2013} or magnetically mediated interactions during merger~\cite{eastMultimessengerSignalsBlack2021}. The gravitational waveform contains information about the binary’s orbital dynamics and tidal interactions. Accurate modeling of these waveforms is critical for interpreting current and future detections~\cite{Gonzalez2026,abacHigherModeNRTidal2025}.

Unlike ejecta properties or remnant disk masses, which require electromagnetic observations or detailed numerical modeling to constrain, the gravitational waveform is directly accessible to detectors. Inferring binary properties from the observed strain requires waveform models that capture both disruptive and nondisruptive mergers. We selected these configurations to support the development of future BHNS models and to test existing semi-analytical models in the sparsely sampled region around the tidal-disruption threshold, where small changes in binary parameters can determine whether the neutron star disrupts.

Numerical simulations of BHNS mergers share features of both binary black hole (BBH) and binary neutron star (BNS) simulation frameworks, but must additionally model the interaction of neutron star matter with the black hole. Depending on the mass ratio, black hole spin, and neutron star equation of state, the neutron star may plunge into the black hole largely intact or undergo varying degrees of tidal disruption~\cite{foucartBlackHoleneutronStar2013,thompsonModelingGravitationalWave2020}. It is difficult for analytical waveform models to reproduce the effects of this variation on the gravitational wave signal. Although gravitational wave observations of BHNS mergers are now available~\cite{abbottObservationGravitationalWaves2021}, the numerical relativity (NR) waveform data available for the development and calibration of these models remain limited.

For the first BHNS detections, parameter estimation was performed using both BHNS and BBH waveform models. The two BHNS models used in these analyses~\cite{thompsonModelingGravitationalWave2020,matasAlignedspinNeutronstarblackholeWaveform2020} account for tidal effects and neutron star disruption, but are limited to the dominant $(2,2)$ mode of the spherical harmonic expansion of the strain. The BBH models, on the other hand, include higher-order modes but neither tides nor disruption. More recently, Gonzalez et al.~\cite{Gonzalez2026} developed a BHNS waveform model that includes higher-order modes and the effects of orbital eccentricity. Much of the NR data used to calibrate BHNS waveform models comes from relatively short simulations designed to explore tidal disruption. Fewer simulations are long enough to construct hybrid analytical/numerical waveforms covering both inspiral and merger. Increasing the number of long and accurate BHNS waveforms is useful both for testing existing semi-analytical models and for constructing NR surrogate models. The latter interpolate numerical waveforms across the region of parameter space sampled by their training data~\cite{fieldFastPredictionEvaluation2014}.

Previous numerical-relativity studies have explored BHNS mergers through substantially larger simulation campaigns, often using shorter waveforms to sample broader regions of parameter space. Lackey et al. performed 134 simulations spanning neutron star equations of state, mass ratios, neutron star masses, and aligned black-hole spins, using these simulations to construct an inspiral-merger-ringdown waveform model \cite{lackeyExtractingEquationState2014}. More recently, Gonzalez et al. presented 52 new BHNS simulations targeting systems with significant tidal disruption and publicly released the numerical data through the CoRe database \cite{Gonzalez2026}. BHNS systems have also been simulated with the BAM code, including studies of the dependence of the merger on masses, spins, and equations of state \cite{Chaurasia2021}. These efforts provide broader coverage of disruption and merger phenomenology than the catalog presented here. The complementary goal of the present work is to provide long (12-15 orbits), high-accuracy SpEC waveforms deliberately sampling the non-spinning BHNS parameter space in and around the disruption regime, with sufficient waveform duration and accuracy to support model validation and construction. These waveforms will be released as part of the SxS database upon publication. The SxS database already contains 10 BHNS simulations of more than 10 orbits~\cite{foucartHighaccuracyWaveformsBlack2021}. These simulations however sample narrow and, in some cases, physically unlikely regions of the BHNS parameter space (e.g. highly spinning neutron stars). The current study takes a more systematic approach to the exploration of the BHNS parameter space.

We use geometrized units with \(G=c=1\) throughout this manuscript.

\section{Parameter Dependence of BHNS Waveforms}
\label{sec:waveform_physics}

For a non-spinning, quasi-circular BHNS binary, we characterize the component masses by the total mass \(M=M_{\rm BH}+M_{\rm NS}\) and the mass ratio \(q=M_{\rm BH}/M_{\rm NS}\).

Tidal interactions between the neutron star and black hole introduce phase corrections in the late inspiral that depend on the neutron star's internal structure. These effects are characterized at leading order by the dimensionless tidal deformability
\begin{equation}
\Lambda_2 = \frac{2}{3} k_2
\left(\frac{R_{\rm NS}}{M_{\rm NS}}\right)^5,
\end{equation}
where \(k_2\) is the quadrupolar Love number, \(R_{\rm NS}\) is the neutron star radius, and \(M_{\rm NS}\) is its mass.

Because \(\Lambda_2\) depends strongly on the neutron star compactness, measurements of tidal deformability can constrain \(R_{\rm NS}\) and, through the neutron star mass-radius relation, the equation of state of cold dense matter.

For consistency with the LALSimulation implementation used to generate the semi-analytical waveforms in this work \cite{lalsuite}, we take object 1 to be the black hole and object 2 to be the neutron star. Thus,
\(\Lambda_1=\Lambda_{\rm BH}=0\) and
\(\Lambda_2=\Lambda_{\rm NS}\).
For \(q=M_{\rm BH}/M_{\rm NS}\), the reduced tidal deformability of the binary is therefore
\begin{equation}
\tilde{\Lambda}
=
\frac{16}{13}
\frac{1+12q}{(1+q)^5}\Lambda_2 .
\end{equation}
Throughout this work, \(\Lambda_2\) denotes the tidal deformability of the neutron star, while \(\tilde{\Lambda}\) denotes the reduced tidal deformability of the binary.


We characterize non-spinning, quasi-circular BHNS waveforms by \((M,q,\Lambda_2)\). For vacuum binaries at fixed mass ratio and dimensionless spins, changing the total mass exactly rescales the waveform in time and amplitude. For BHNS binaries, an analogous rescaling appears to hold approximately at fixed \((q,\Lambda_2)\). This rescaling is exact in current analytical models of the inspiral, but not necessarily through disruption or for models that would include tidal interactions at all orders. However, we attempted one simulation of BHNS systems with different total masses but the same $q,\Lambda_2$, and found differences in the waveforms well below current numerical errors. As a result, at current numerical accuracy, we treat the available parameter space as 2-dimensional. We note that the use of this rescaling can be a little subtle for BHNS binaries: if the mass of the BH and NS are multiplied by a constant factor but $\Lambda_2$ is kept constant, we are effectively changing our choice of equation of state (as $\Lambda_2$ varies rapidly with mass for a fixed equation of state). And for a given $\Lambda_2$, there is usually only a narrow range of neutron star masses compatible with existing astrophysical constraints. For example, $\Lambda_2=2000$ remains a reasonable value for very low mass neutron stars ($1.1M_\odot$) but is ruled out by existing observations for $M_{\rm NS}\sim 1.4M_\odot$~\cite{abbottGW170817ObservationGravitational2017}.



All waveforms presented here are extracted using extrapolation to null infinity and presented in dimensionless form, scaled by the total mass of the system. Details of the simulation setup, resolution testing, and waveform extraction procedure are provided below.

\section{Numerical Methods and Waveform Extraction}

\subsection{Simulation framework}

All simulations presented here are performed using \texttt{SpEC}, which numerically evolves the Einstein field equations coupled to general relativistic hydrodynamics. SpEC uses a hybrid approach in which the spacetime metric is evolved on a pseudospectral grid, while matter fields are evolved on a finite-difference grid using high-resolution shock-capturing (HRSC) methods. This dual-grid infrastructure allows for both high accuracy in smooth spacetime regions and robust handling of fluid discontinuities.

The evolution of the spacetime metric is performed using the generalized harmonic formulation of Einstein’s equations, with constraint damping to suppress instabilities~\cite{szilagyiKeyElementsRobustness2014}. The fluid is evolved in conservative form using MP5 reconstruction, a Roe-type Riemann solver, and standard low-density positivity and floor treatments~\cite{sureshAccurateMonotonicityPreservingSchemes1997,ahnHybridFluxMethod2019}. For the reconstruction and Riemann solver, we follow the application of these methods to general relativistic simulations described in~\cite{radiceHighorderFullyGeneralrelativistic2014}. Our treatment of low-density regions is described in~\cite{foucartBlackHoleneutronStar2013}.

Initial data for each binary configuration are constructed using the extended conformal thin-sandwich formalism, assuming irrotational flow in the neutron star and a conformally flat spatial metric. The neutron star is modeled with a cold spectral equation of state~\cite{lindblomSpectralRepresentationsNeutronstar2010,foucartSmoothEquationsState2019}, supplemented by a thermal pressure component using a $\Gamma_{\text{th}} = 1.75$ prescription. All black holes are initially non-spinning. Starting from quasi-circular initial data, we iteratively reduce the orbital eccentricity using the procedure of Ref.~\cite{buonannoReducingOrbitalEccentricity2011}. The residual eccentricity \(e\) is a coordinate-based estimate inferred from oscillations in the early orbital evolution after removing the secular inspiral trend. We target \(e\lesssim 0.003\) and report the residual estimates in Table~\ref{tab:bhns_simulations}. As we focus on the gravitational wave signal only, we ignore magnetic fields and neutrinos in all simulations.

All simulations use the same equation of state, chosen from those generated in~\cite{foucartSmoothEquationsState2019} for its ability to produce neutron stars with $\Lambda_2 \in [100,2500]$ by varying the gravitational mass of the neutron star $M_{\rm NS} \in [1.11,1.89]$. Because our aim here is to isolate the dependence on $(q,\Lambda_2)$, we keep the EOS fixed and use the approximate total-mass scaling discussed in Sec.~\ref{sec:waveform_physics}. This is sufficient for the targeted parameter-space study considered here without introducing an additional dependence on the EOS. In the notation of~\cite{foucartSmoothEquationsState2019}, its parameters are $\Gamma_0=2$, $\rho_0=4.47172\times10^{-5}$, $P_0=3.36649\times10^{-8}$, $\gamma_2=0.496894$, $\gamma_3=-0.121708$. It has a maximum mass of $2.39M_\odot$.

We consider three different finite-difference resolutions. Our standard resolution (hereafter L1) is chosen to place $90$ grid cells across the average diameter of the neutron star, as measured in the initial data. Our low and high resolutions (L0 and L2) use $76$ and $112.5$ grid cells across the diameter of the neutron star, respectively. The grid is built out of small blocks of $20^3-30^3$ cells that are only created in regions where matter is present. After merger, we use fixed mesh refinement, with the finest grid having the same spacing as during inspiral, and a size of $\sim 2.5$ times the diameter of the neutron star. Each coarser grid is twice as large and with half the resolution. The pseudospectral grid uses adaptive mesh refinement, with the number of basis functions chosen to target a specific truncation error. That truncation error scales as $(\Delta x)^{5}$, with $\Delta x$ the finite-difference grid spacing. The pseudospectral mesh refinement methods are described in more detail in~\cite{foucartBlackHoleneutronStar2013}. The pseudospectral grid itself is constructed out of spherical shells surrounding the compact objects and in the wave zone, a filled sphere at the center of the neutron star, as well as a filled cylinder and cylindrical shells to connect these three regions. During and after merger, the regions close to the black hole are instead covered with wedges whose faces follow curves of constant radius / spherical angles.

We continue the evolution in this way up to a time $t_{\rm end} = t_{\rm merge} + 1\,{\rm ms} (M/M_\odot)$, with $M = M_{\rm NS}+M_{\rm BH}$ the total mass of the system and $t_{\rm merge}$ the time at which $50\%$ of the neutron star has crossed the excision surface surrounding the black hole. At that point, we stop evolving the fluid and excise a small spherical region outside of the black hole that moves outwards at a speed slightly higher than the speed of light. This allows us to follow the gravitational waves as they propagate to our largest extraction radii, without the high cost of evolving the remnant black hole-disk system. In geometrical units, $t_{\rm end} = t_{\rm merge} + 200M$. We can easily see from the waveforms presented below that this is enough time to capture the rapid decay of the gravitational wave signal after a BHNS merger.

\subsection{Gauge conditions and evolution}

The simulations use a damped harmonic gauge to evolve the spacetime coordinates, which promotes stable evolution through merger by smoothly controlling gauge degrees of freedom. This gauge condition suppresses large coordinate distortions by driving the coordinates toward harmonic gauge in a time- and space-dependent manner, reducing grid stretching near the black hole and neutron star. Gauge source functions are dynamically adjusted to minimize coordinate artifacts near merger and remnant formation, as discussed in~\cite{foucartBlackHoleneutronStar2013}.

Black holes are excised from the computational domain using an inner boundary placed within the apparent horizon. No boundary conditions are required at the excision surface, since all characteristic fields are outgoing at this surface in the chosen formulation. Apparent horizons are tracked throughout the simulation to monitor black hole properties and ensure proper excision.


\subsection{Waveform extraction and extrapolation}
\label{subsec:extraction}

For an observer at angular position $(\theta,\phi)$, the complex strain is decomposed into spin-weighted spherical-harmonic modes as
\begin{equation}
\begin{aligned}
h(t,\theta,\phi) &= h_{+}(t,\theta,\phi)-i h_{\times}(t,\theta,\phi) \\
                &= \sum_{\ell,m} h_{\ell m}(t)\,{}_{-2}Y_{\ell m}(\theta,\phi).
\end{aligned}
\end{equation}
SpEC computes the strain modes $h_{\ell m}$ from Regge--Wheeler--Zerilli master functions evaluated on finite-radius extraction spheres. This avoids the double time integration required when obtaining the strain from $\psi_{4}$; the extracted modes are subsequently extrapolated to future null infinity~\cite{boyleExtrapolatingGravitationalwaveData2009}.

Waveforms are extracted at 20 finite radii between $100M$ and $450M$, and then extrapolated to future null infinity \( \mathscr{I}^+ \) using a polynomial fit in inverse radius \( 1/r \) at fixed values of retarded time. The extrapolated waveform approximates the signal that would be measured by an asymptotic observer in the wave zone.

The retarded time is computed as
\[
t_{\text{ret}} = t - r_{\text{eff}},
\]
where \( r_{\text{eff}} \) is an adjusted coordinate radius that aligns waveform features across different extraction spheres. This correction accounts for gauge effects and small variations in the coordinate location of the extraction surfaces.

At each fixed retarded time, we fit the waveform mode \( h_{\ell m}(t_{\text{ret}}, r) \) to a polynomial in \( 1/r \),
\[
h_{\ell m}(t_{\text{ret}}, r) = h_{\ell m}^{(0)}(t_{\text{ret}}) + \sum_{k=1}^{N} \frac{h_{\ell m}^{(k)}(t_{\text{ret}})}{r^k},
\]
where \( h_{\ell m}^{(0)} \) is interpreted as the waveform extrapolated to infinite radius. The polynomial degree \( N \) is referred to as the extrapolation order. Higher-order extrapolation can, in principle, reduce finite-radius errors but may also amplify gauge noise or numerical artifacts, particularly near merger. The SXS binary black hole catalog also uses polynomial fits in inverse radius to extrapolate the strain to future null infinity~\cite{scheelSXSBBHCatalog2025}.

We perform extrapolation using orders \( N = 2 \), \( 3 \), and \( 4 \), and use the variation among these results to estimate extrapolation-induced uncertainties. These are included in our overall error budget in Section~\ref{sec:numerical_accuracy}.

For waveform comparisons, we align pairs of waveforms by applying constant time and phase shifts over an interval extending from the end of the initial junk-radiation transient through merger. The shifts are chosen to minimize the \(L^2\)-norm of the phase difference over the alignment window. This procedure fixes only the relative time and phase; waveform amplitudes are not rescaled.

\subsection{Simulation set and parameter-space coverage}
We analyze a targeted set of fifteen high-accuracy BHNS simulations designed to investigate the effects of varying mass ratio and neutron star tidal deformability. The chosen binary configurations vary the mass ratio of the system as well as the neutron star mass (and thus $\Lambda_2$), while holding the equation of state fixed. The fifteen simulations analyzed in this study span a range of neutron star tidal deformabilities \((\Lambda_2 = 505.2\ \text{to}\ 2552.2)\) and mass ratios \((q = 2.5\) to \(5.0)\). While values of \(\Lambda_2 = 2552.2\) are larger than expected for a canonical \(1.4\,M_\odot\) neutron star, substantially larger tidal deformabilities can occur for lower-mass neutron stars even for equations of state consistent with constraints from GW170817~\cite{abbottPropertiesBinaryNeutron2019}. These configurations therefore probe the strongly deformable end of the physically relevant parameter space and enhance our sensitivity to tidal-disruption effects. Similarly, we restrict the mass ratio to \(q \leq 5\) because disruption is suppressed at higher mass ratios for non-spinning black holes. By varying only the mass ratio and tidal deformability, we isolate their influence on the waveform while avoiding additional complexity from changing the equation of state. This approach reflects the fact that \(\Lambda_2\) and \(q\) are expected to capture the dominant physical effects relevant to gravitational wave emission (see Section~\ref{sec:waveform_physics} for further discussion). Additional physical and numerical parameters for each binary configuration, including eccentricity and grid resolution, are summarized in Table~\ref{tab:bhns_simulations}.

\begin{figure}[!tp]
\centering
\includegraphics[width=\columnwidth]{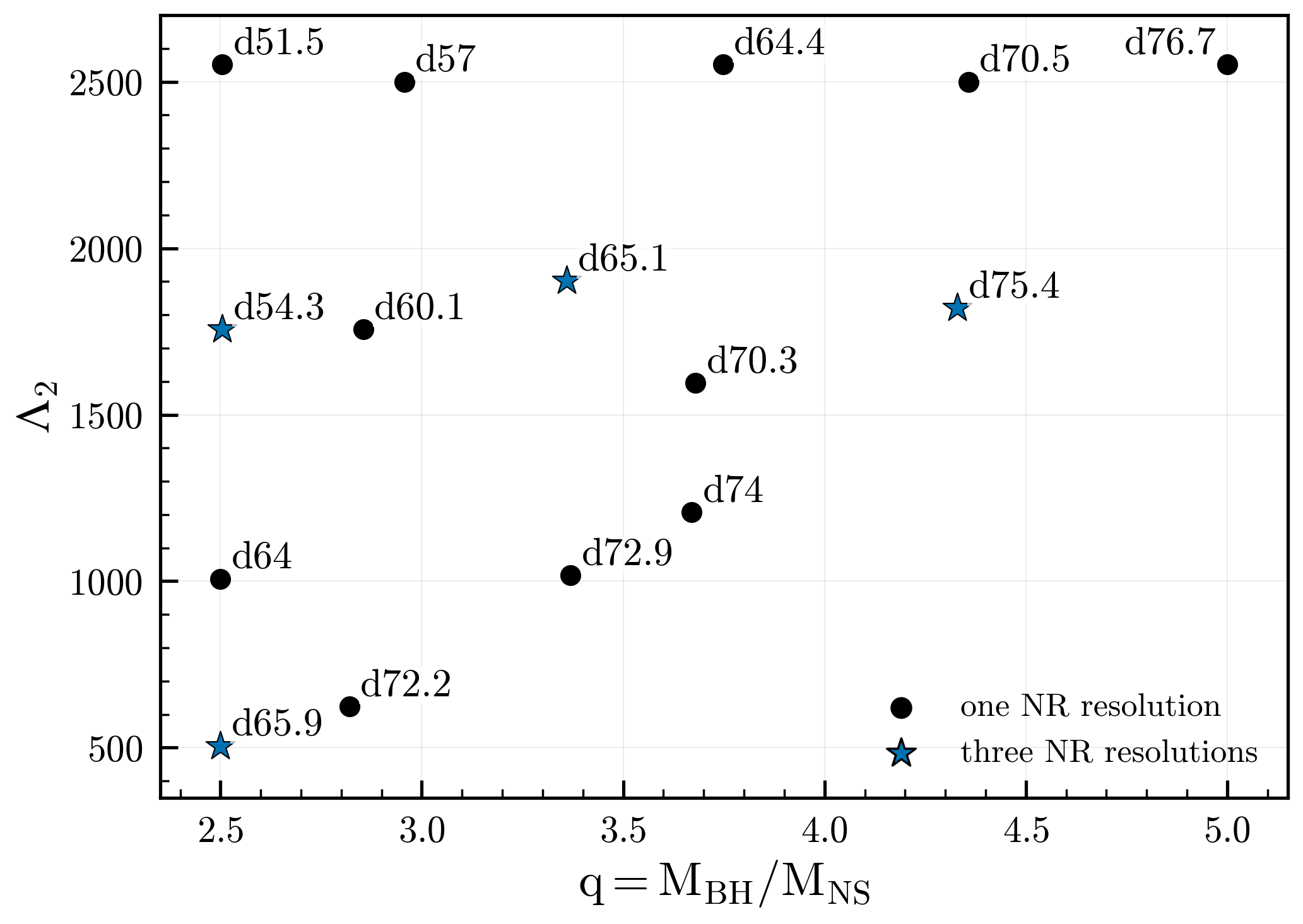}
\caption{Parameter-space coverage of the 15 BHNS simulations analyzed in this work. The simulations are shown as a function of the mass ratio $q=M_{\rm BH}/M_{\rm NS}$ and neutron star tidal deformability $\Lambda_2$. Black circles indicate configurations available at one numerical resolution, while blue stars indicate configurations available at three resolutions. Point labels give the simulation identifiers used in Table~\ref{tab:bhns_simulations}.}
\label{fig:bhns_parameter_space}
\end{figure}

Figure~\ref{fig:bhns_parameter_space} shows the resulting coverage in the \(q\)-\(\Lambda_2\) plane. The configurations were selected to sample the non-spinning BHNS parameter space in and around the tidal-disruption threshold, where small changes in mass ratio or tidal deformability can produce qualitatively different merger outcomes. 

\begin{table*}[!tp]
\centering
\caption{Overview of the 15 BHNS simulations. The numerical part of each case label approximates the initial coordinate separation in simulation units. The mass ratio is \(q=M_{\rm BH}/M_{\rm NS}\), and the residual orbital eccentricity \(e\) is listed in units of \(10^{-3}\). The neutron star tidal deformability is \(\Lambda_2\), and the reduced tidal deformability is \(\widetilde{\Lambda}=\frac{16}{13}\frac{1+12q}{(1+q)^5}\Lambda_2\). The initial orbital angular frequency is scaled by the initial ADM mass and reported as \(\Omega_0 M_{\rm ADM}\). The peak time \(t_p\) is the time of maximum amplitude of the \(N=2\) extrapolated \((2,2)\) mode in the native waveform time coordinate. The model fits begin at case-dependent times between \(50M\) and \(150M\) in that coordinate, where \(M=M_{\rm BH}+M_{\rm NS}\). The initial finite-difference grid spacing at resolution level \(L\) is reported as \(\Delta x/M_{\rm NS}\). Cases marked with an asterisk have \(L=0,1,2\), with grid spacings listed in that order. All other cases have only \(L=1\).}
\label{tab:bhns_simulations}

\small
\setlength{\tabcolsep}{2.4pt}
\renewcommand{\arraystretch}{1.12}

\resizebox{\textwidth}{!}{%
\begin{tabular}{
@{}
l
S[table-format=1.3]
S[table-format=1.3]
S[table-format=4.1]
S[table-format=3.1]
S[table-format=1.4]
S[table-format=4.1]
c
@{\hspace{7pt}\vrule\hspace{7pt}}
l
S[table-format=1.3]
S[table-format=1.3]
S[table-format=4.1]
S[table-format=3.1]
S[table-format=1.4]
S[table-format=4.1]
c
@{}
}
\toprule
Case
& {$q$}
& {{$e\;(10^{-3})$}}
& {$\Lambda_2$}
& {$\widetilde{\Lambda}$}
& {$\Omega_0 M_{\rm ADM}$}
& {$t_p/M$}
& {$\Delta x/M_{\rm NS}$}
&
Case
& {$q$}
& {{$e\;(10^{-3})$}}
& {$\Lambda_2$}
& {$\widetilde{\Lambda}$}
& {$\Omega_0 M_{\rm ADM}$}
& {$t_p/M$}
& {$\Delta x/M_{\rm NS}$}
\\

\cmidrule(lr){1-8}
\cmidrule(lr){9-16}

d51.5
& 2.505 & 1.70 & 2552.2 & 184.5 & 0.0188 & 3170.4
& 0.13
&
d70.3
& 3.679 & 1.10 & 1595.0 & 39.5 & 0.0206 & 2966.3
& 0.12
\\

d54.3$^{*}$
& 2.504 & 1.70 & 1756.8 & 127.1 & 0.0192 & 2992.2
& 0.15/0.12/0.10
&
d70.5
& 4.357 & 1.31 & 2500.0 & 37.2 & 0.0221 & 2631.1
& 0.13
\\

d57
& 2.957 & 0.815 & 2500.0 & 115.8 & 0.0195 & 3092.9
& 0.13
&
d72.2
& 2.820 & 0.705 & 623.9 & 32.9 & 0.0188 & 3420.7
& 0.10
\\

d60.1
& 2.855 & 0.395 & 1756.8 & 89.6 & 0.0191 & 3264.3
& 0.12
&
d72.9
& 3.369 & 0.918 & 1017.9 & 32.6 & 0.0199 & 3143.6
& 0.11
\\

d64
& 2.500 & 3.03 & 1007.1 & 73.2 & 0.0175 & 3956.5
& 0.11
&
d74
& 3.670 & 0.832 & 1208.0 & 30.1 & 0.0205 & 2994.1
& 0.11
\\

d64.4
& 3.748 & 0.424 & 2552.2 & 59.9 & 0.0211 & 2769.0
& 0.13
&
d75.4$^{*}$
& 4.330 & 1.26 & 1820.6 & 27.6 & 0.0217 & 2785.2
& 0.15/0.12/0.10
\\

d65.1$^{*}$
& 3.360 & 0.724 & 1901.9 & 61.4 & 0.0199 & 3140.9
& 0.15/0.12/0.10
&
d76.7
& 5.000 & 0.562 & 2552.2 & 24.6 & 0.0229 & 2543.5
& 0.13
\\

d65.9$^{*}$
& 2.500 & 2.55 & 505.2 & 36.7 & 0.0199 & 2754.8
& 0.12/0.10/0.08
&
\multicolumn{8}{c}{}
\\

\bottomrule
\end{tabular}%
}
\end{table*}

\section{Numerical Accuracy and Error Budget}
\label{sec:numerical_accuracy}
Four of our fifteen BHNS configurations were simulated at three numerical resolutions, denoted Lev0 (low), Lev1 (medium), and Lev2 (high). These differ in the number of spectral coefficients used to evolve the metric and the number of grid points in the fluid domain. To quantify numerical error, we compare the gravitational-wave phase at different resolutions after fitting constant time and phase shifts as described in Sec.~\ref{subsec:extraction}. The initial data satisfy the Einstein constraint equations and represent a quasi-equilibrium BHNS binary. Because they omit the prior inspiral history, the neutron star can exhibit transient fluid oscillations, and the spacetime contains a burst of spurious gravitational radiation at early times. These initial-data transients typically decay within the first few milliseconds of evolution. We chose case-dependent alignment start times between \(50M\) and \(150M\) by visually inspecting the strain amplitude and instantaneous gravitational-wave frequency for the end of the initial junk-radiation burst. For the \(q=2.500\), \(\Lambda_2=505.2\) configuration, we repeated the alignment with start times of \(100M\), \(150M\), and \(200M\), holding the end of the fitting window fixed at the SpEC \((2,2)\) amplitude peak. Across these trials, the full-common-interval overlaps varied by at most \(5\times10^{-4}\), and the absolute phase residuals at merger varied by at most \(0.02\,\mathrm{rad}\) for the three LALSimulation models.

We estimate the total phase error $\phi_T$ by adding the numerical truncation, waveform extrapolation, and mass-loss contributions in quadrature. The mass-loss estimate follows Ref.~\cite{foucartHighaccuracyWaveformsBlack2021}.
\begin{equation}
\phi_T = \sqrt{\phi_{\rm dis}^2 + \phi_{\rm ext}^2 + \phi_{\rm dM}^2}.
\end{equation}
We estimate the truncation error from phase differences between resolutions at fixed extrapolation order $N=2$. Assuming second-order convergence, the medium- and high-resolution waveforms give
\begin{equation}
\phi_{\rm dis} = 1.7 \left| \phi_{\rm med}^{(2)} - \phi_{\rm high}^{(2)} \right|.
\end{equation}
The low- and high-resolution waveforms give the alternative estimate
\begin{equation}
\phi_{\rm dis}^{\rm alt} = 0.7 \left| \phi_{\rm low}^{(2)} - \phi_{\rm high}^{(2)} \right|.
\end{equation}
The prefactors follow from the assumed scaling of the truncation error with grid spacing, $\phi_{\rm dis}\propto(\Delta x)^2$. We use the larger of the two estimates at each time. Errors from the spectral and finite-difference grids can have different convergence rates and opposite signs, so a single resolution pair can underestimate the phase error through cancellation~\cite{Knight:2023kqw}.

\begin{figure}[htbp]
  \centering
  \begin{subfigure}[!tp]{\columnwidth}
    \centering
    \includegraphics[width=\columnwidth]{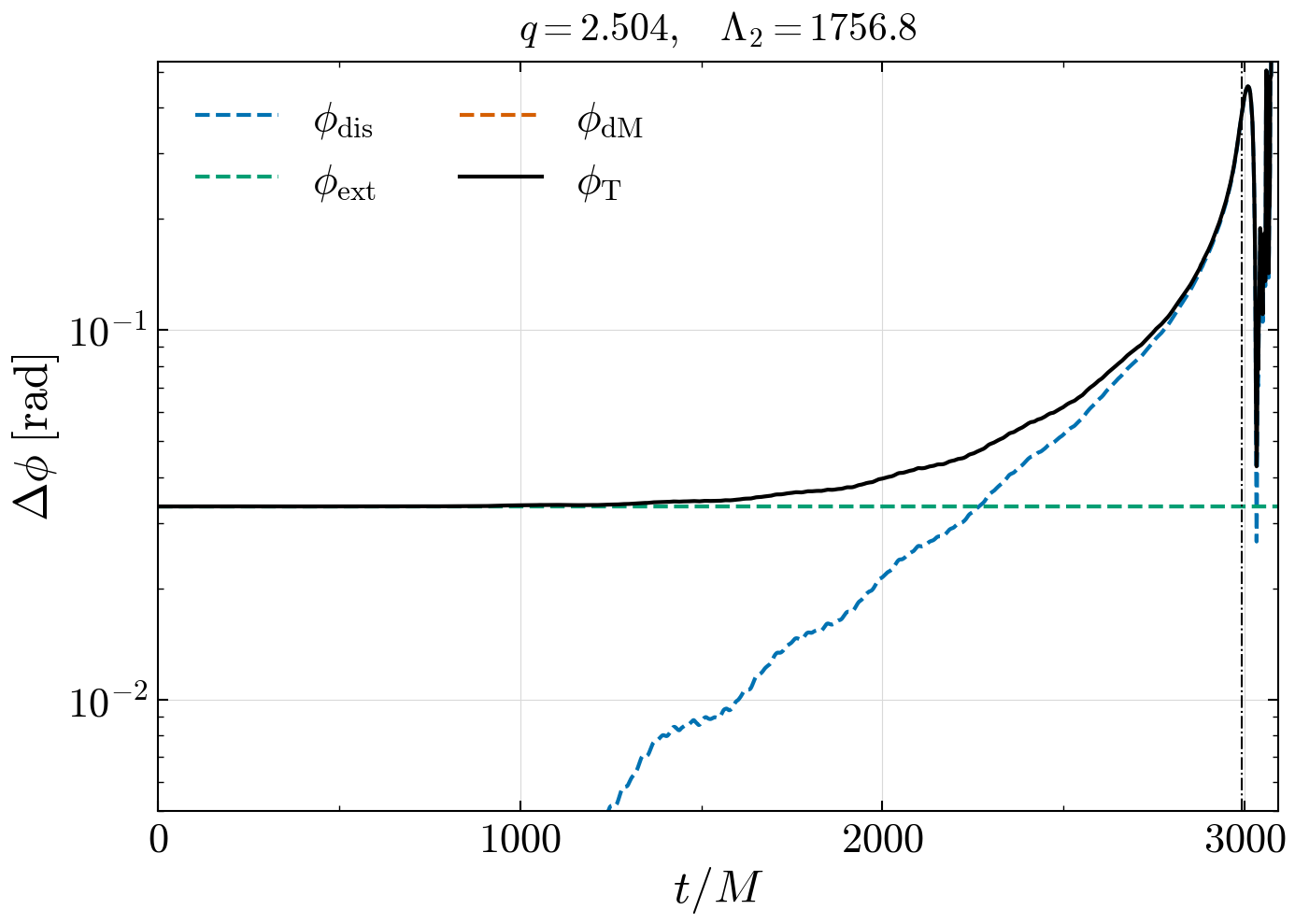}
    \label{fig:phase_error_1800_2.5}
  \end{subfigure}
  \vspace{0.5em}
  \begin{subfigure}[!tp]{\columnwidth}
    \centering
    \includegraphics[width=\columnwidth]{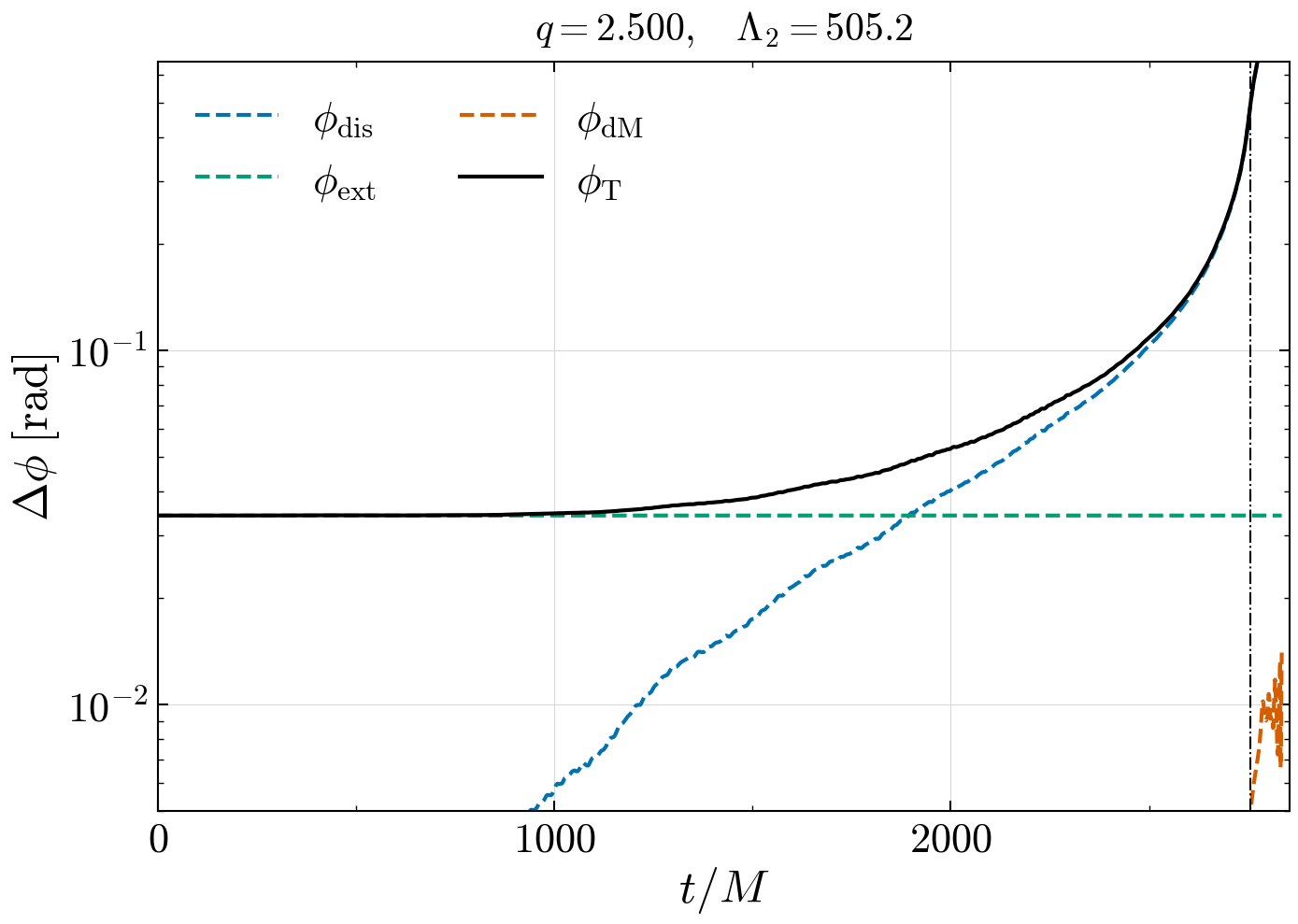}
    \label{fig:phase_error_500_2.5}
  \end{subfigure}
  \caption{Phase error budget for two BHNS simulations: \(q=2.504\), \(\Lambda_2=1756.8\) (top), and \(q=2.500\), \(\Lambda_2=505.2\) (bottom). The total phase error $\Delta\phi_T$ (solid black) combines the numerical truncation estimate $\Delta\phi_{\rm dis}$ (dashed blue), the extrapolation estimate $\Delta\phi_{\rm ext}$ (dashed green), and an upper bound on the phase error due to mass loss through the outer boundary $\Delta\phi_{\rm dM}$ (dashed red; bottom panel only). The truncation estimate compares resolutions at fixed extrapolation order $N=2$. The extrapolation estimate is the maximum premerger value of the $N=3$ minus $N=2$ phase difference at Lev2, shown as a constant. The vertical dot-dashed line marks the approximate time of merger.}

  \label{fig:phase_error_summary}
\end{figure}

For the extrapolation contribution, we compare the $N=2$ and $N=3$ phases at the highest resolution. We take the maximum signed difference over the premerger samples and use that value as a constant in Fig.~\ref{fig:phase_error_summary}.
\begin{equation}
\phi_{\rm ext} = \max_{t_i<t_{\rm peak}} \left[ \phi_{\rm high}^{(3)}(t_i) - \phi_{\rm high}^{(2)}(t_i) \right].
\end{equation}

Finally, the mass loss error $\phi_{\rm dM}$ is estimated using the empirical expression:
\begin{equation}
\phi_{\rm dM} = \phi_{\rm merger} \times \frac{\Delta M_{\rm bound}}{M_{\rm bound}},
\end{equation}
where \(\phi_{\rm merger}\) is the accumulated gravitational wave phase at merger, and \(\Delta M_{\rm bound}/M_{\rm bound}\) quantifies the fraction of bound matter lost through the outer boundary during the simulation. These procedures follow the methodology of Ref.~\cite{foucartHighaccuracyWaveformsBlack2021}. The individual and total phase error contributions are illustrated in Fig.~\ref{fig:phase_error_summary} for two representative BHNS simulations.

\begin{figure}[htbp]
  \centering
  \begin{subfigure}[!tp]{\columnwidth}
    \centering
    \includegraphics[width=\columnwidth]{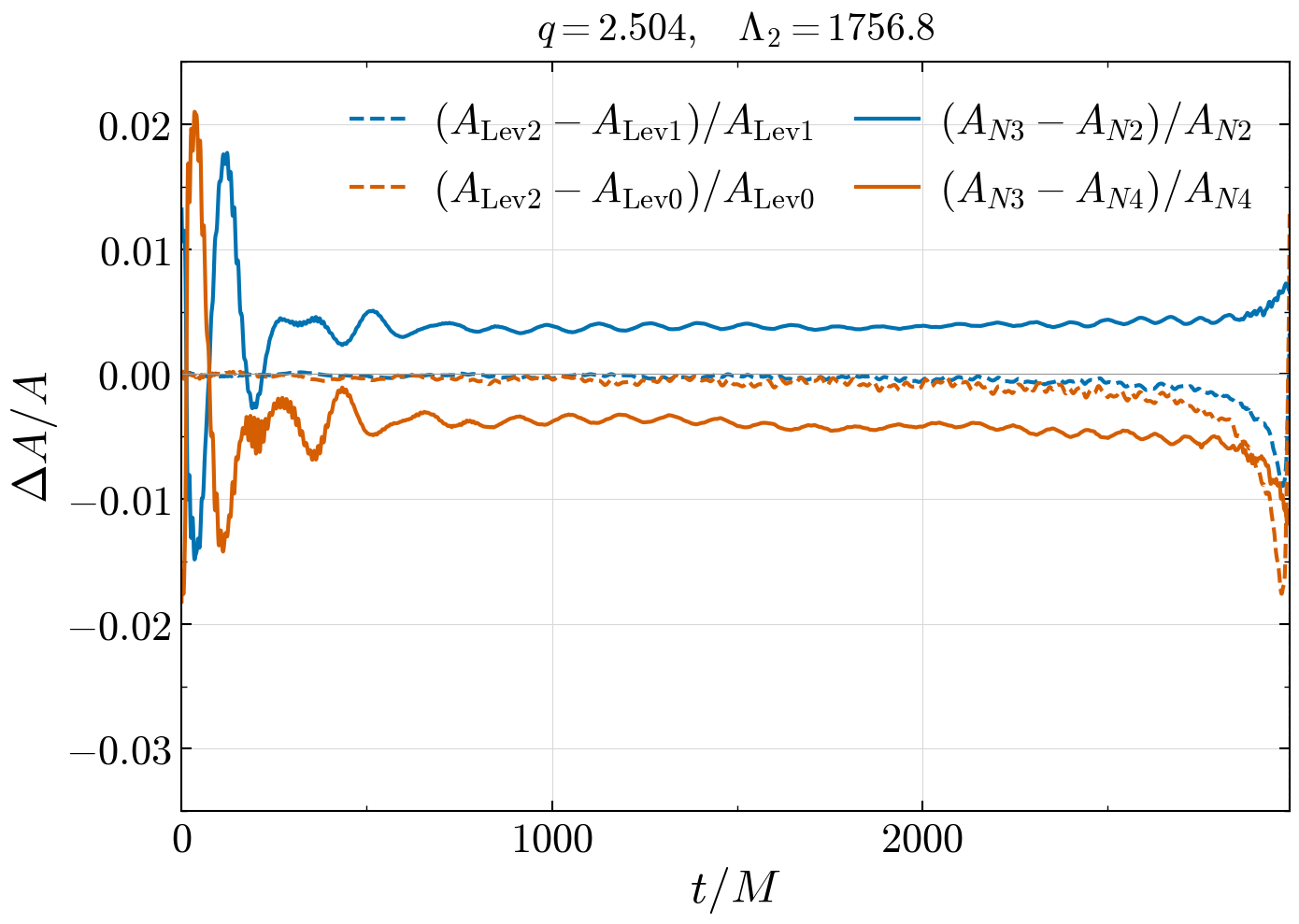}
    \label{fig:amp_diff_1800_2.5}
  \end{subfigure}
  \vspace{0.5em}
  \begin{subfigure}[!tp]{\columnwidth}
    \centering
    \includegraphics[width=\columnwidth]{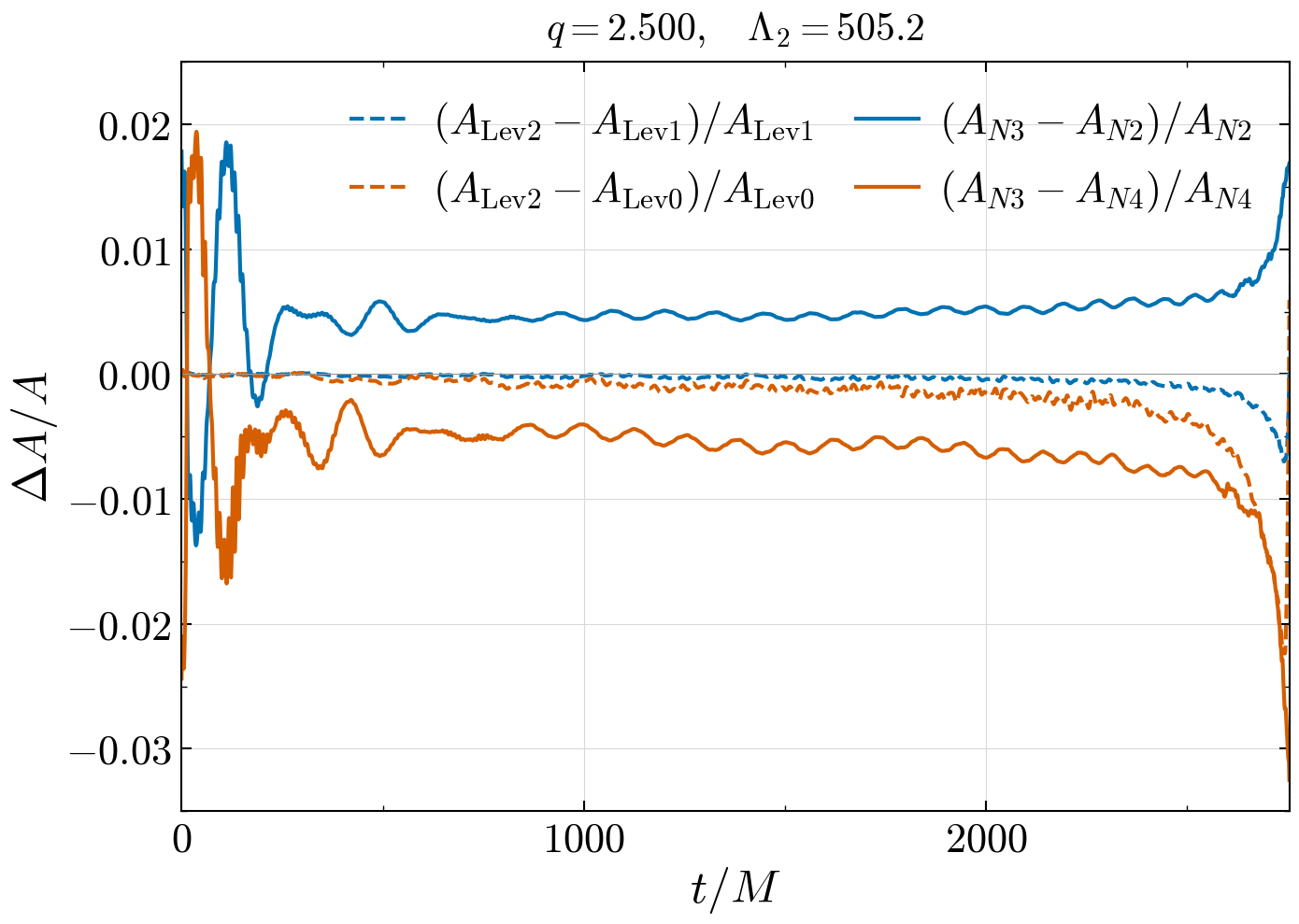}
    \label{fig:amp_diff_2500_2.5}
  \end{subfigure}
  \caption{Residual amplitude differences for two BHNS configurations due to numerical truncation (differences between resolutions Lev2–Lev1 and Lev2–Lev0) and extrapolation uncertainty (differences between extrapolation orders N3–N2 and N3–N4). Top: \(\Lambda_2=1756.8\), \(q=2.504\). Bottom: \(\Lambda_2=505.2\), \(q=2.500\). Amplitude discrepancies remain small during inspiral and grow near merger, highlighting increased sensitivity to numerical resolution and extrapolation procedure as tidal disruption approaches. The curves are shown through the peak of $|h_{22}|$.}
  \label{fig:amp_diff_summary}
\end{figure}

Phase uncertainties during the inspiral are typically less than $0.1$ radians, while near-merger phase errors remain below $0.4$ radians for the dominant $(2,2)$ mode. Residual amplitude differences resulting from numerical truncation (resolution differences) and extrapolation order choices are shown explicitly in Fig.~\ref{fig:amp_diff_summary}. The extrapolated numerical waveforms are presented in dimensionless time units of $t/M$. The waveform peak is defined at the maximum of $|h_{22}(t)|$, and waveforms are aligned for comparison over an interval of time spanning from the end of the junk radiation through merger, as described in Sec.~\ref{subsec:extraction}. In each panel, solid curves show differences between extrapolation orders N3--N2 and N3--N4, while dashed curves show differences between numerical resolutions Lev2--Lev1 and Lev2--Lev0. These differences are shown for two representative BHNS systems with the same mass ratio but different tidal deformabilities. For the two configurations shown, fractional amplitude differences remain below approximately 1\% during most of the inspiral, excluding the initial junk-radiation interval, and reach a few percent near the waveform peak. Across the four multiresolution configurations, the phase uncertainty does not show a systematic increase with mass ratio. 

\vspace{1em}

\section{Comparison with Semi-Analytical Waveform Models}
\label{subsec:waveform_model_comparison}

We compare the extrapolated numerical waveforms to three LALSimulation models and TEOBResumS-Dal\'i. The latter also allows us to examine individual subdominant modes. Since our simulations involve non-spinning black holes with no orbital precession, models that omit precessional effects remain suitable for this comparison. Unless otherwise noted, all SpEC waveforms are extrapolated to null infinity and serve as the numerical reference against which models are evaluated.

\noindent \textbf{IMRPhenomNSBH}~\cite{thompsonModelingGravitationalWave2020}: This aligned-spin waveform model is specifically designed for BHNS binaries. It incorporates tidal interactions using the NRTidalv2 framework \cite{dietrichImprovingNRTidalModel2019} and models the disruption of the neutron star by the black hole. While it captures the dominant tidal and disruption effects relevant to BHNS systems, the model does not include precession or higher-order modes.\\
\noindent \textbf{IMRPhenomPv2\_NRTidalv2}~\cite{dietrichImprovingNRTidalModel2019}: This waveform model builds on the IMRPhenomPv2 baseline for precessing binary black holes, incorporating tidal interactions through the NRTidalv2 framework. The tidal corrections are calibrated to numerical simulations of binary neutron star systems \cite{dietrichImprovingNRTidalModel2019, dietrichHighResolutionNumericalRelativity2018,dietrichMatterImprintsWaveform2019,dietrichClosedformTidalApproximants2017}. The model captures the inspiral phase of BHNS or BNS systems, tapering the signal to zero near the expected merger frequency of two neutron stars. It does not include higher-order modes or attempt to model neutron star disruption by a black hole companion, limiting its accuracy for systems with strong tidal disruption.\\
\noindent \textbf{SEOBNRv4\_ROM\_NRTidalv2\_NSBH}~\cite{matasAlignedspinNeutronstarblackholeWaveform2020}: This aligned-spin waveform model is tailored for BHNS binaries. It is constructed as a reduced-order-model (ROM) approximation to the frequency-domain signal predicted by the SEOBNRv4 effective-one-body (EOB) model. The waveform incorporates tidal interactions via the NRTidalv2 framework \cite{dietrichImprovingNRTidalModel2019} and accounts for neutron star disruption by the black hole. Like other models in this family, it does not include higher-order modes or precession effects.\\
\noindent \textbf{TEOBResumS-Dal\'i}~\cite{Gonzalez2026}: This multipolar effective-one-body model includes BHNS-specific corrections to the phase and amplitude of the waveform, and can be used for both precessing and eccentric systems. It is the only model used here that provides predictions for higher-order modes of the waveform. For the higher-mode comparisons, we generated the TEOBResumS-Dal\'i waveforms using Git commit \texttt{2893dce4}.\\
\noindent \textbf{SEOBNRv4}~\cite{boheImprovedEffectiveonebodyModel2017}: This aligned-spin, non-precessing waveform model is part of the effective{\allowbreak}-{\allowbreak}one{\allowbreak}-{\allowbreak}body family and is calibrated to numerical relativity simulations of binary black hole mergers. It forms the basis for several extensions that incorporate tidal effects, such as SEOBNRv4T and SEOBNRv4\_ROM\_NRTidalv2\_NSBH, but in its base form does not model tidal interactions or neutron star disruption. \\

\begin{figure}[htb]
    \centering
    \includegraphics[width=\columnwidth]{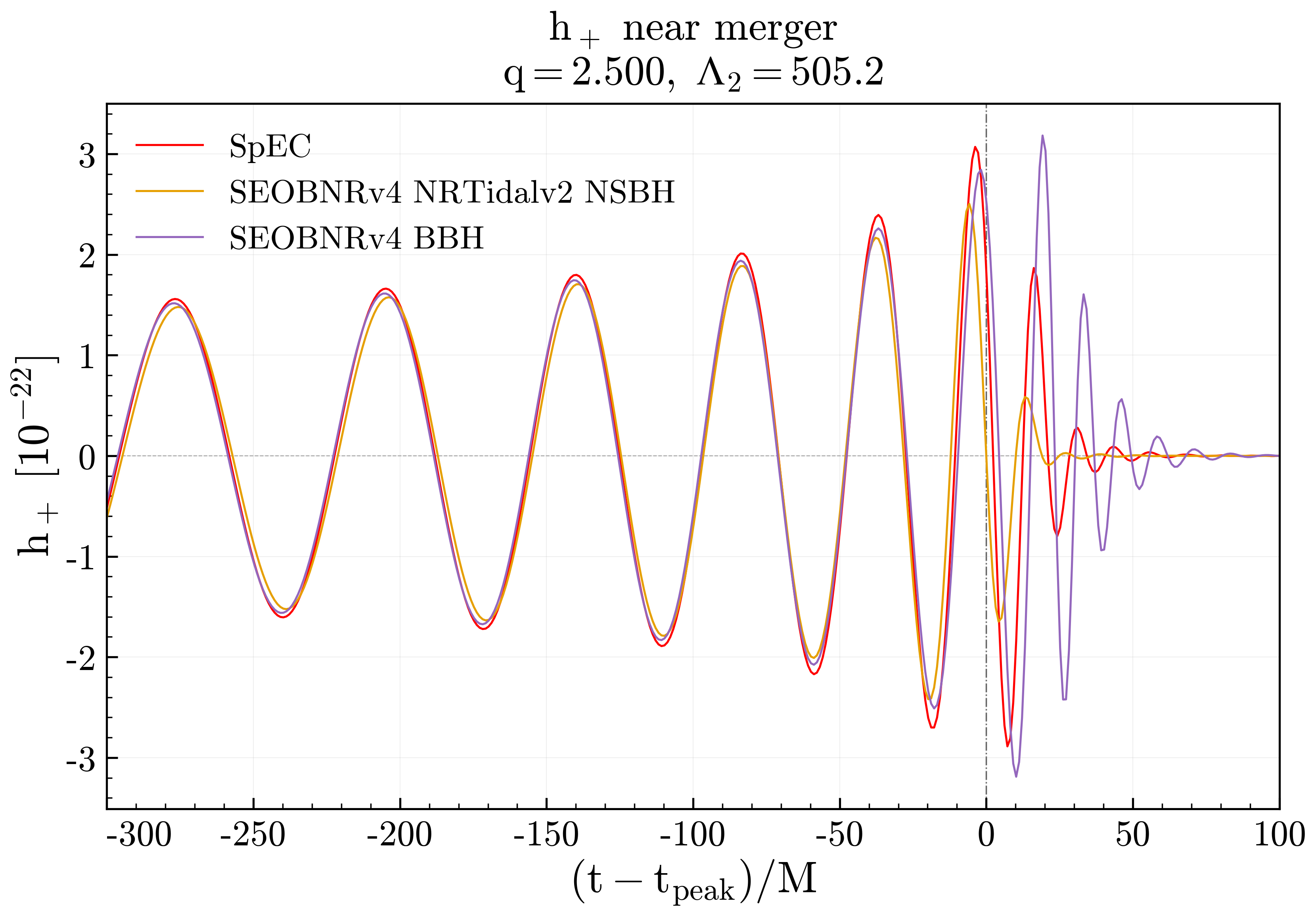}
    \caption{
    Comparison between the BHNS-specific waveform model \texttt{SEOBNRv4\allowbreak\_ROM\allowbreak\_NRTidalv2\allowbreak\_NSBH}, the BBH model \texttt{SEOBNRv4}, and NR data for a binary with $\Lambda_2 = 505.2$ and $q = 2.500$. Although both models match the NR waveform well during inspiral, only the BHNS model captures the disruption-induced amplitude suppression and early termination. The BBH model continues beyond merger, reflecting the absence of tidal physics in its construction.
    }
    \label{fig:seob_bbh_comparison_500_2p5}
\end{figure}

Before turning to the full set of numerical relativity waveform comparisons, we first illustrate a key physical distinction between two related waveform models: \texttt{SEOBNRv4{\allowbreak}\_ROM{\allowbreak}\_NRTidalv2\_NSBH}, which incorporates tidal disruption effects, and its vacuum baseline, \texttt{SEOB{\allowbreak}NRv4}, which models BBH coalescence. Figure~\ref{fig:seob_bbh_comparison_500_2p5} shows both models aligned to NR for a system with $\Lambda_2 = 505.2$ and $q = 2.500$. Both models agree closely with the NR waveform during early inspiral. Near merger, the BHNS model better reproduces the suppression and rapid decay of the NR strain amplitude. This comparison highlights the importance of finite-size tidal effects, which distinguish BHNS coalescences from BBH mergers. Since BBH models are already highly accurate, isolating the differences relative to BHNS simulations helps assess how well waveform models capture matter effects and tidal disruption.

\subsection{Dominant-mode comparison}
\label{subsec:dominant_mode_comparison}

\begin{figure*}[htbp]
    \centering

    \includegraphics[width=0.48\textwidth]{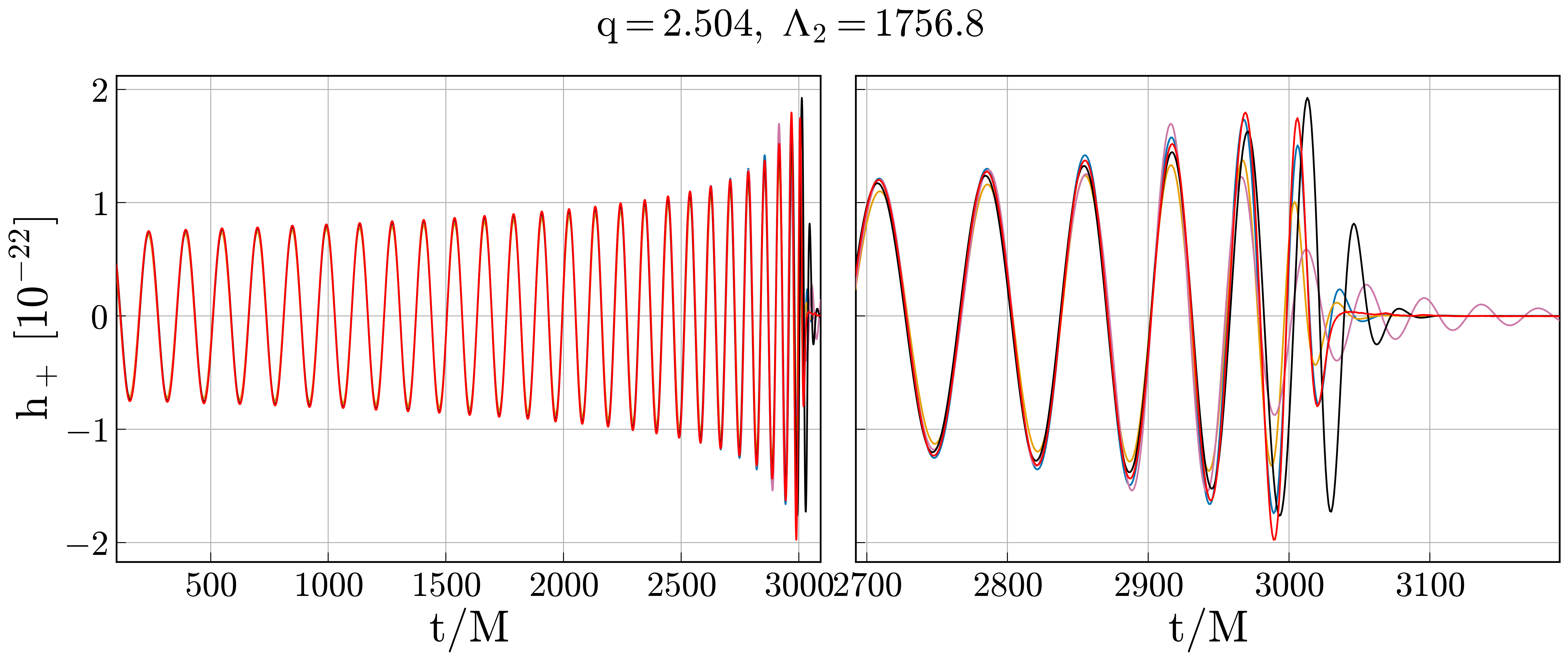}
    \hfill
    \includegraphics[width=0.48\textwidth]{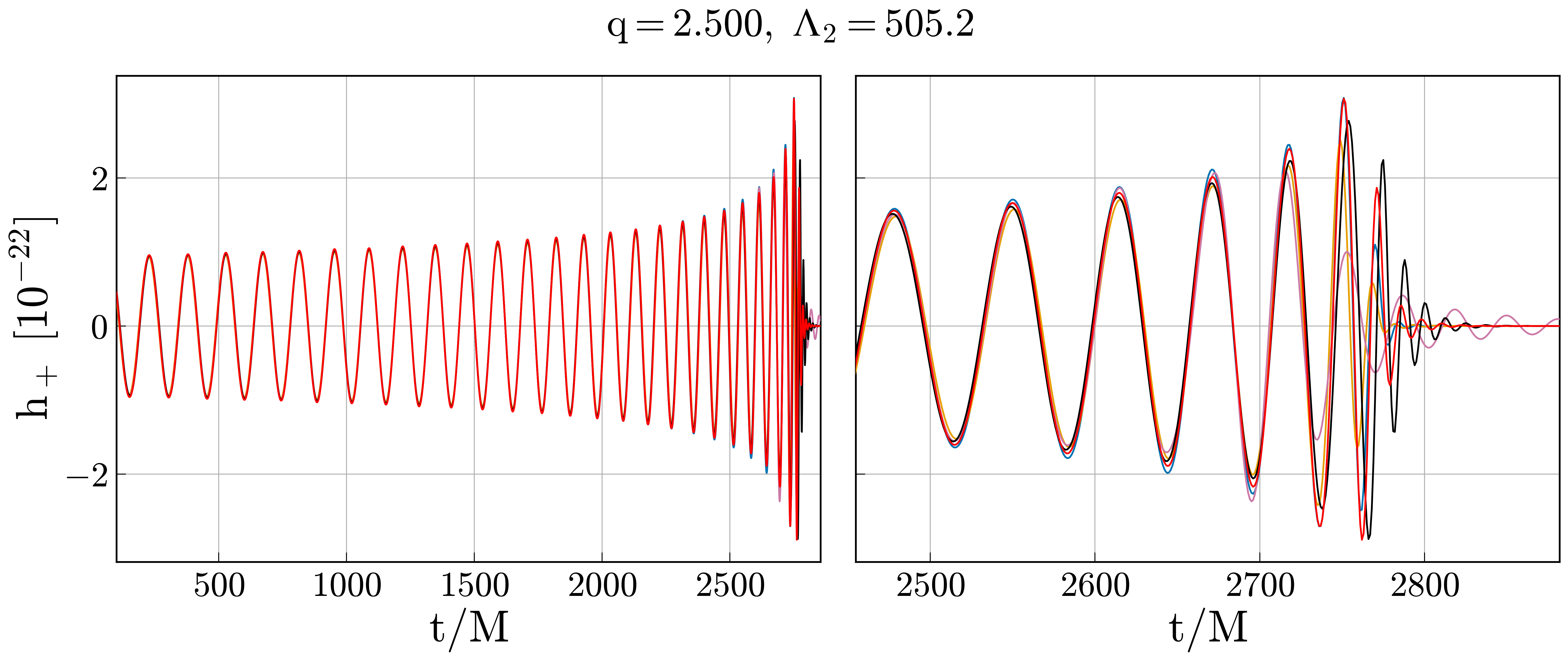}

    \vspace{0.5em}

    \includegraphics[width=0.48\textwidth]{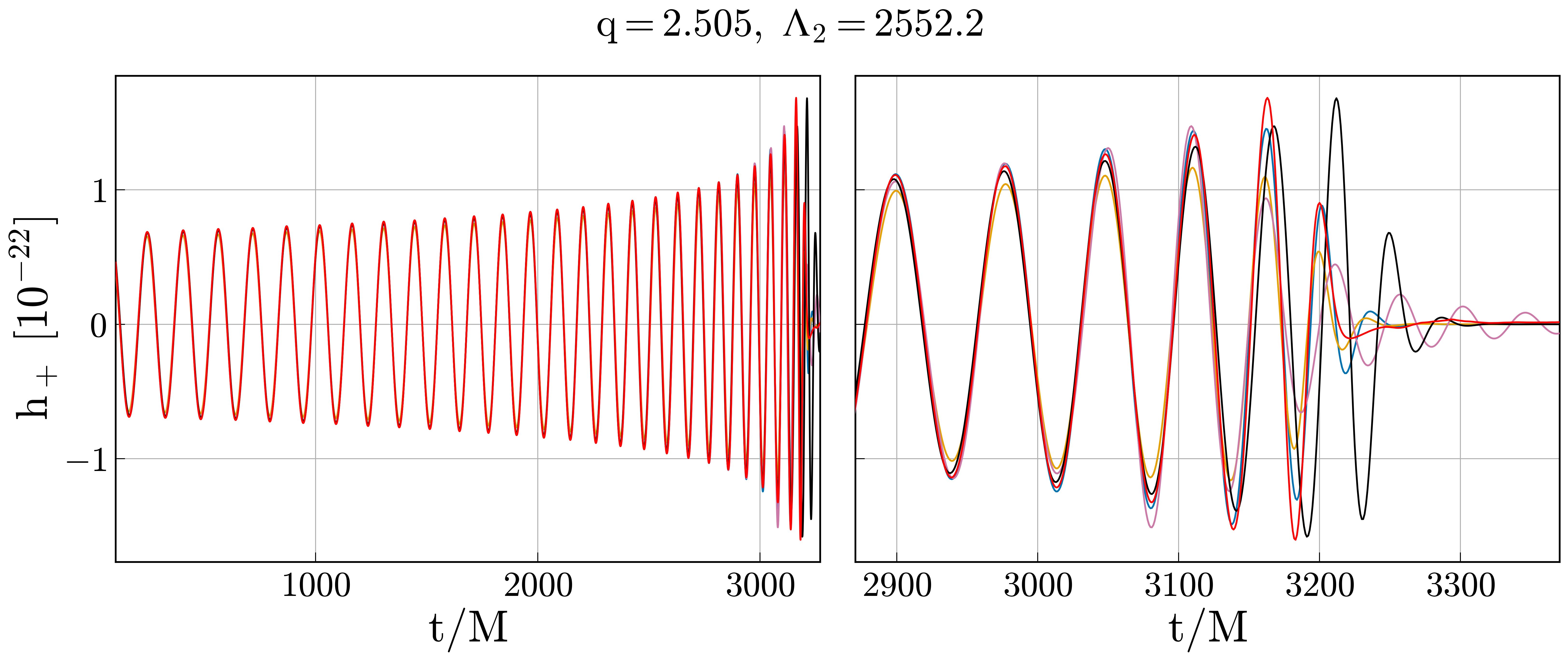}
    \hfill
    \includegraphics[width=0.48\textwidth]{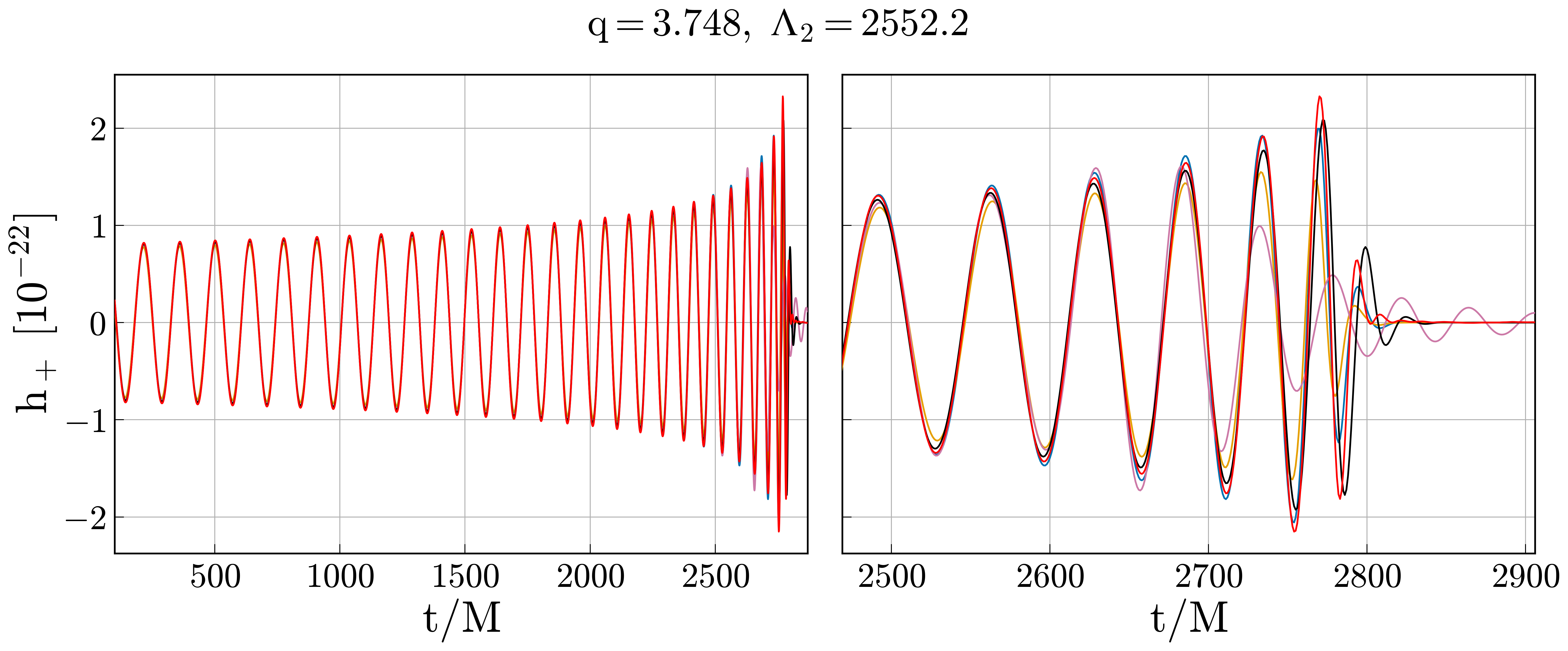}

    \vspace{0.5em}

    \includegraphics[width=0.48\textwidth]{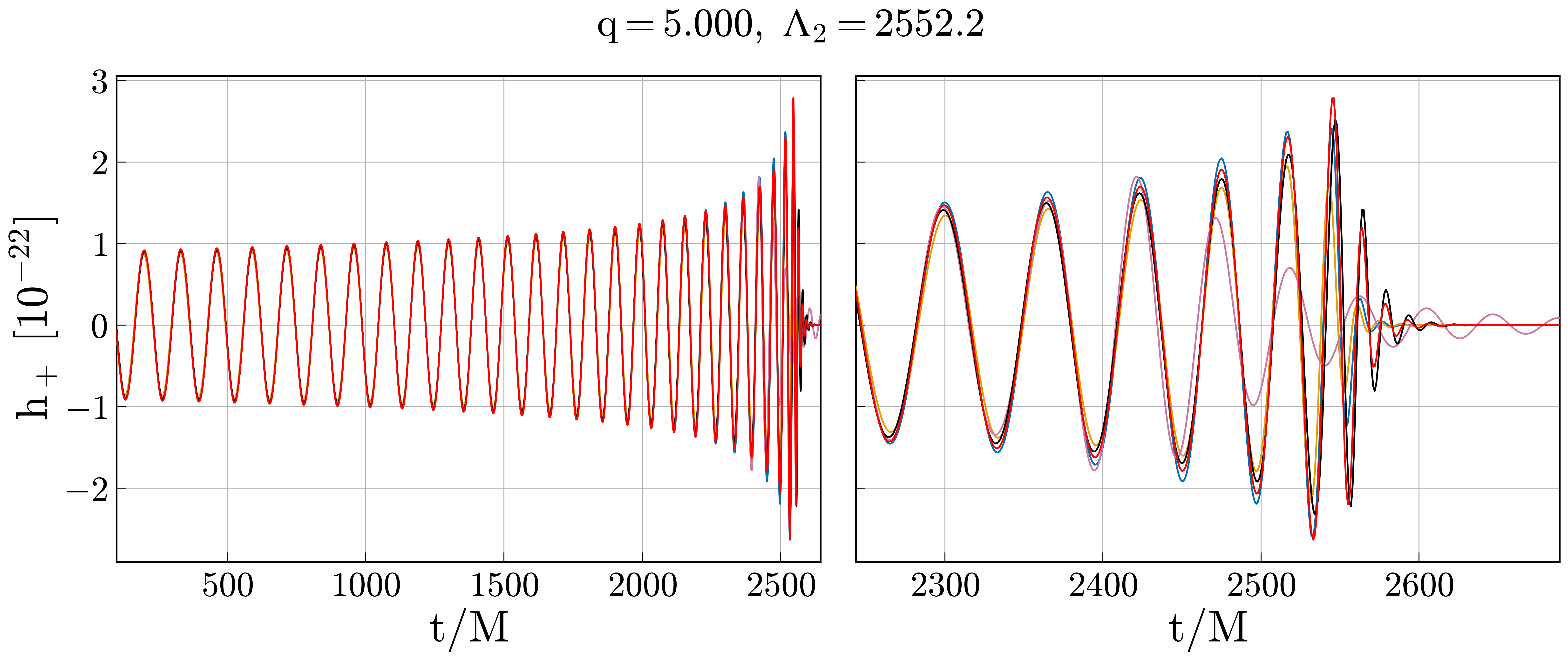}

    \vspace{0.25em}

    \includegraphics[width=0.92\textwidth]{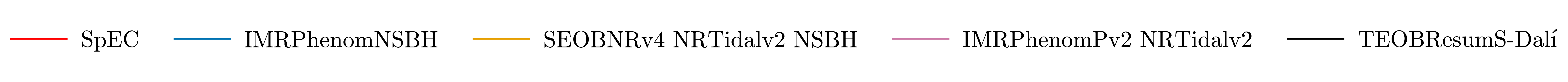}

    \caption{Comparison of the face-on gravitational-wave strain \(h_+\) from the SpEC simulations with semi-analytical model predictions from IMRPhenomNSBH, SEOBNRv4\_ROM\_NRTidalv2\_NSBH, IMRPhenomPv2\_NRTidalv2, and TEOBResumS-Dal\'i, for five representative BHNS configurations. For each configuration, the left panel shows the full available waveform and the right panel enlarges the late inspiral, merger, and postmerger region.}
    \label{fig:waveform_comparisons}
\end{figure*}

To visually assess the agreement between numerical and model waveforms, we plot the extrapolated gravitational-wave strain \(h_+(t)\) for a face-on observer (\(\iota=0\)) for a subset of our binary configurations alongside predictions from the four waveform models. The waveforms are aligned in time and phase by minimizing the phase difference over a broad time window extending from the end of the junk radiation through merger, consistent with the alignment method described earlier. We show both the full waveforms and zoomed-in views around merger to highlight differences. These comparisons, presented in Fig.~\ref{fig:waveform_comparisons}, provide an intuitive sense of model performance across varying mass ratios and neutron star compactness.
Fig.~\ref{fig:waveform_comparisons} includes mildly disrupting systems (e.g. the $q=5$ case and the $\Lambda_2=505.2$ case) and binaries with strong disruption. Across all cases, the advantage of the BHNS-specific models is clearly visible in the merger phase. Errors do not however appear particularly correlated with the strength of tidal disruption.

\begin{figure*}[!tp]
    \centering
    \includegraphics[width=\textwidth]{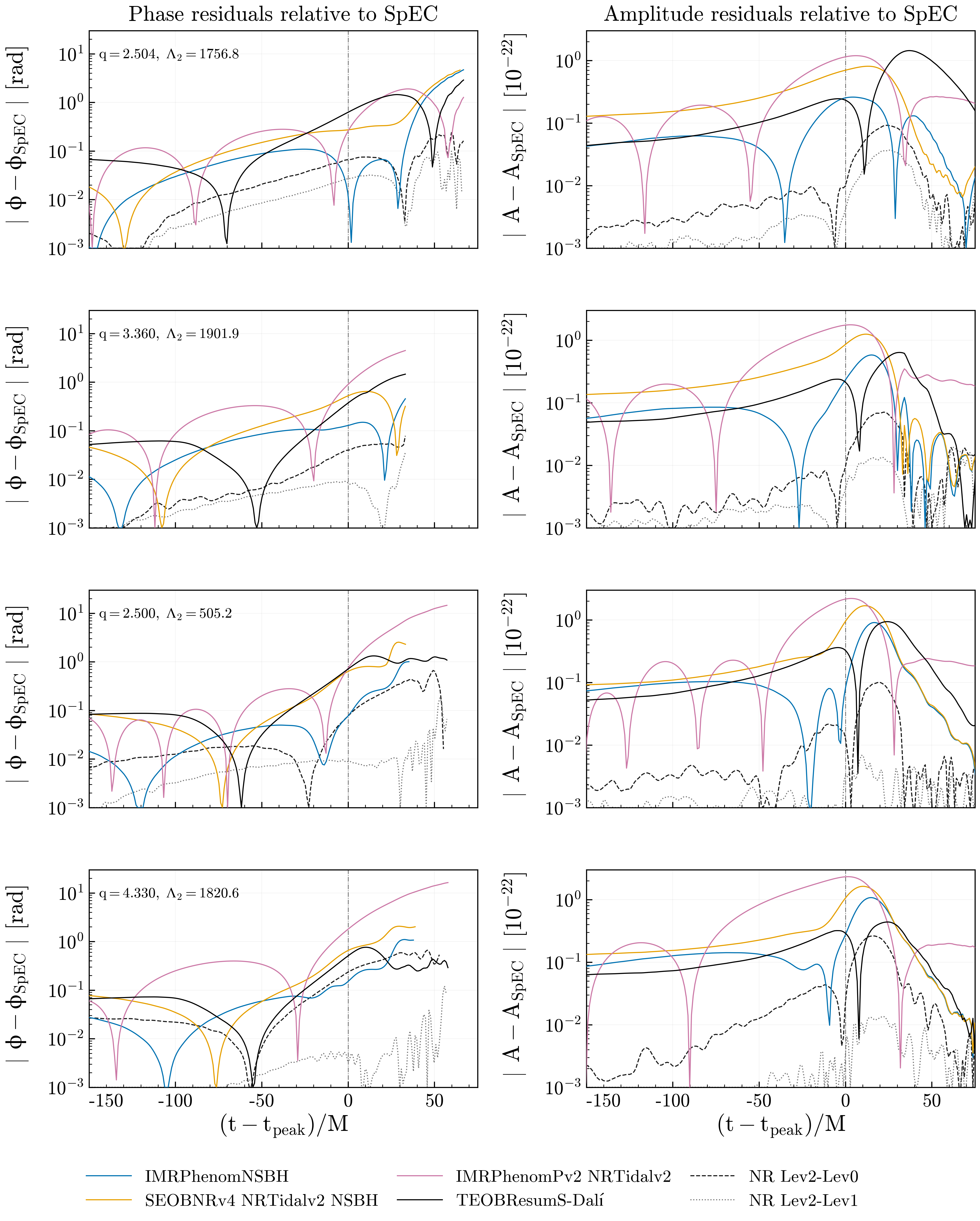}
    \caption{Residual phase ($\Delta\phi$) and amplitude ($\Delta A$) differences relative to the Lev2 SpEC waveform for the four multi-resolution BHNS configurations. All panels use common logarithmic vertical scales, with values below $10^{-3}$ shown at the plotting floor. Phase curves terminate when either waveform falls below one percent of its peak amplitude. Time is measured relative to the Lev2 peak, marked by the vertical dash-dotted line.}
    \label{fig:ampphase_multires}
\end{figure*}


We quantify waveform agreement using the normalized, unweighted time-domain overlap
\begin{equation}
\mathcal{O}_{\rm TD}=\frac{\langle h_{\rm NR},h_{\rm model}\rangle_{\rm TD}}{\sqrt{\langle h_{\rm NR},h_{\rm NR}\rangle_{\rm TD}\langle h_{\rm model},h_{\rm model}\rangle_{\rm TD}}},
\label{eq:time_domain_overlap}
\end{equation}
where $h_{\rm NR}$ and $h_{\rm model}$ are the complex numerical and model strains, respectively. The inner product is
\begin{equation}
\langle a,b\rangle_{\rm TD}={\rm Re}\left[\sum_i a^*(t_i)b(t_i)\,\Delta t\right],
\label{eq:time_domain_inner_product}
\end{equation}
with $\Delta t$ the sampling interval. Unless otherwise noted, we evaluate $\mathcal{O}_{\rm TD}$ using the time and phase shifts obtained by minimizing the phase residual from the end of the junk-radiation interval through merger. This lets us report the overlap and the phase and amplitude residuals using the same alignment.

Equation~\eqref{eq:time_domain_inner_product} does not include weighting by a detector noise power spectral density. We therefore use $\mathcal{O}_{\rm TD}$ as a detector-independent summary of time-domain waveform agreement, rather than as a conventional faithfulness or mismatch.


Table~\ref{tab:overlap_all15} reports overlaps between the dominant $(2,2)$ mode of each model and the reconstructed face-on SpEC strain. The SpEC reconstruction sums the available $(\ell,2)$ modes from the $N=2$ extrapolation with their face-on spherical-harmonic weights. To assess the contribution of the additional modes, we compared the full SpEC reconstruction, which includes $\ell=2,\ldots,8$ for the $q=5.000$, $\Lambda_2=2552.2$ configuration, with its isolated $(2,2)$ contribution. On the common interval $100M\leq t\leq2543M$, using the same time and phase convention without refitting, the unweighted time-domain overlap was $0.99995$.
The BHNS-specific LALSimulation models perform very well in this dominant-mode comparison. IMRPhenomNSBH gives the largest overlap for all fifteen configurations, with reported values ranging from $0.994$ to $0.999$. The Dal\'i overlaps range from $0.956$ to $0.994$, exceeding those of SEOBNRv4\_ROM\_NRTidalv2\_NSBH in five configurations. All four models give overlaps above $0.94$.


\begin{table*}[!tp]
\centering
\caption{Normalized, unweighted time-domain overlaps between the $(2,2)$ mode of each semi-analytical model and the face-on SpEC strain reconstructed from the available $(\ell,2)$ modes. Each model waveform is aligned to SpEC by fitting one time shift and one constant phase shift before calculating the overlap. The largest overlap in each row is shown in bold.}
\label{tab:overlap_all15}
\small
\setlength{\tabcolsep}{5.5pt}
\begin{tabular}{cccccc}
\toprule
$q$ & $\Lambda_2$ & IMRPhenomNSBH & \shortstack{SEOBNRv4\_ROM\\\_NRTidalv2\_NSBH} & \shortstack{IMRPhenomPv2\\\_NRTidalv2} & TEOBResumS-Dal\'i \\
\midrule
2.505 & 2552.2 & \textbf{0.998} & 0.994 & 0.986 & 0.956 \\
2.504 & 1756.8 & \textbf{0.999} & 0.993 & 0.982 & 0.968 \\
2.957 & 2500.0 & \textbf{0.999} & 0.992 & 0.978 & 0.973 \\
2.855 & 1756.8 & \textbf{0.999} & 0.992 & 0.978 & 0.980 \\
2.500 & 1007.1 & \textbf{0.999} & 0.990 & 0.981 & 0.987 \\
3.748 & 2552.2 & \textbf{0.998} & 0.989 & 0.963 & 0.992 \\
3.360 & 1901.9 & \textbf{0.998} & 0.989 & 0.970 & 0.991 \\
2.500 & 505.2  & \textbf{0.998} & 0.985 & 0.970 & 0.972 \\
3.679 & 1595.0 & \textbf{0.997} & 0.987 & 0.963 & 0.963 \\
4.357 & 2500.0 & \textbf{0.997} & 0.987 & 0.954 & 0.970 \\
2.820 & 623.9  & \textbf{0.997} & 0.984 & 0.971 & 0.983 \\
3.369 & 1017.9 & \textbf{0.997} & 0.984 & 0.965 & 0.982 \\
3.670 & 1208.0 & \textbf{0.997} & 0.985 & 0.962 & 0.986 \\
4.330 & 1820.6 & \textbf{0.994} & 0.983 & 0.952 & 0.988 \\
5.000 & 2552.2 & \textbf{0.996} & 0.987 & 0.945 & 0.994 \\
\bottomrule
\end{tabular}
\end{table*}

\subsection{Relative amplitudes and higher-mode behavior}
\label{subsec:dali_higher_modes}

\begin{figure*}[!tp]
\centering
\includegraphics[width=\textwidth]{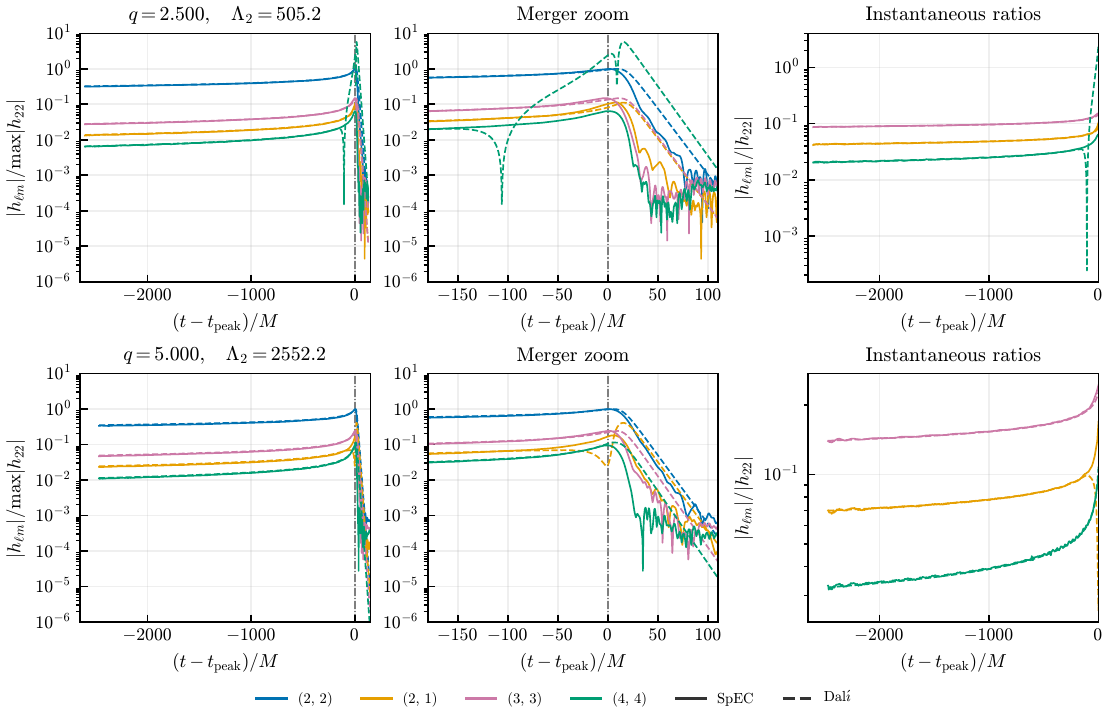}
\caption{Relative mode amplitudes for SpEC (solid) and Dal\'i (dashed). The top row shows $q=2.500$, $\Lambda_2=505.2$, and the bottom row shows $q=5.000$, $\Lambda_2=2552.2$. The left panels show mode magnitudes divided by the peak $(2,2)$ magnitude of the corresponding waveform, and the middle panels zoom in on the same curves around merger. The right panels show the instantaneous ratios $|h_{\ell m}|/|h_{22}|$ through the SpEC $(2,2)$ peak, retaining only times at which both $(2,2)$ magnitudes exceed one percent of their respective peaks. All Dal\'i modes use the $(2,2)$ time translation.}
\label{fig:dali_relative_amplitudes}
\end{figure*}

We examine individual higher modes for the configurations $(q,\Lambda_2)=(2.500,505.2)$ and $(5.000,2552.2)$. Figure~\ref{fig:dali_relative_amplitudes} illustrates their amplitudes relative to the dominant $(2,2)$ mode.
During inspiral in both SpEC configurations, the $(3,3)$ mode has the largest amplitude among the subdominant modes shown, followed by $(2,1)$ and $(4,4)$. The ratios of these mode amplitudes to the $(2,2)$ amplitude are larger in the $q=5$ configuration and generally increase toward merger. Their contributions to the observed strain depend on the viewing orientation.

The only BHNS waveform model providing higher order modes is Dal\'i.
For the systems simulated here, Fig.~\ref{fig:dali_relative_amplitudes} shows that, up to $300M$ before the peak of the SpEC waveform, the difference between SpEC and Dal\'i in the amplitude ratios $|h_{21}|/|h_{22}|$ and $|h_{33}|/|h_{22}|$ is less than $4\%$ in both configurations. Larger differences occur near merger. The largest errors are observed for the $(4,4)$ mode at $q=2.5$: its amplitude develops a pronounced dip followed by a sharp spike near merger, reaching approximately $5.6$ times Dal\'i's own $(2,2)$ peak amplitude. In SpEC, the $(4,4)$ peak is only approximately $0.064$ times the $(2,2)$ peak amplitude. The same large spike is absent in the $q=5$ case. In that case, we see a milder late-time disagreement in the amplitude of the $(2,1)$ mode.

We compare the individual $(2,1)$ and $(3,3)$ modes of TEOBResumS-Dal\'i against SpEC for all fifteen configurations. For each mode, we fit a time translation and a constant phase shift by minimizing the squared phase residual before evaluating the normalized, unweighted time-domain overlap. These comparisons do not involve a sum over modes or an aligned multimode waveform.

We consider two alignment intervals, both beginning at the case-specific time chosen to exclude junk radiation. The first extends through the peak of the SpEC $(2,2)$ amplitude. The second ends $300M$ before that peak, allowing us to assess earlier-inspiral agreement separately from late-time discrepancies. For the latter alignment, we evaluate overlaps over both the fitting interval and the final $300M$ before the peak, holding the fitted time and phase shifts fixed.

\begin{table*}[!tp]
\centering
\caption{Individual-mode, unweighted time-domain overlaps between SpEC and TEOBResumS-Dal\'i (revision \texttt{2893dce4}). We fit a separate time and phase shift for each mode to assess agreement in that mode. These overlaps do not probe the relative phase coherence of the modes in a combined waveform. Full-interval overlaps use alignment through the SpEC $(2,2)$ amplitude peak and are evaluated over the common available waveform interval. Early and late overlaps instead use alignment ending $300M$ before that peak: early overlaps cover the post-junk fitting interval, and late overlaps cover the final $300M$ before the peak without refitting.}
\label{tab:dali_higher_modes_corrected}
\small
\setlength{\tabcolsep}{5pt}
\begin{tabular}{cccccccc}
\toprule
 & & \multicolumn{2}{c}{Full interval}
 & \multicolumn{2}{c}{Early}
 & \multicolumn{2}{c}{Late} \\
$q$ & $\Lambda_2$ & $(2,1)$ & $(3,3)$
& $(2,1)$ & $(3,3)$ & $(2,1)$ & $(3,3)$ \\
\midrule
2.505 & 2552.2 & 0.522 & 0.855 & 0.999927 & 0.999872 & 0.467 & 0.747 \\
2.504 & 1756.8 & 0.471 & 0.883 & 0.999950 & 0.999942 & 0.405 & 0.737 \\
2.957 & 2500.0 & 0.601 & 0.968 & 0.999960 & 0.999967 & 0.573 & 0.958 \\
2.855 & 1756.8 & 0.428 & 0.983 & 0.999947 & 0.999962 & 0.357 & 0.972 \\
2.500 & 1007.1 & 0.371 & 0.977 & 0.999741 & 0.999850 & 0.292 & 0.962 \\
3.748 & 2552.2 & 0.512 & 0.716 & 0.999967 & 0.999990 & 0.357 & 0.396 \\
3.360 & 1901.9 & 0.802 & 0.805 & 0.999964 & 0.999988 & 0.319 & 0.218 \\
2.500 &  505.2 & 0.312 & 0.954 & 0.999943 & 0.999920 & 0.249 & 0.835 \\
3.679 & 1595.0 & 0.546 & 0.949 & 0.999959 & 0.999938 & 0.355 & 0.833 \\
4.357 & 2500.0 & 0.353 & 0.903 & 0.999954 & 0.999922 & 0.301 & 0.765 \\
2.820 &  623.9 & 0.313 & 0.948 & 0.999917 & 0.999892 & 0.229 & 0.749 \\
3.369 & 1017.9 & 0.893 & 0.970 & 0.999955 & 0.999950 & 0.670 & 0.961 \\
3.670 & 1208.0 & 0.557 & 0.975 & 0.999964 & 0.999973 & 0.396 & 0.989 \\
4.330 & 1820.6 & 0.338 & 0.678 & 0.999961 & 0.999965 & 0.291 & 0.383 \\
5.000 & 2552.2 & 0.274 & 0.481 & 0.999965 & 0.999964 & 0.249 & 0.432 \\
\bottomrule
\end{tabular}
\end{table*}

Table~\ref{tab:dali_higher_modes_corrected} shows earlier-inspiral overlaps exceeding $0.9997$ for both modes across all fifteen configurations. These values characterize agreement over the intervals used for alignment. Holding the fitted shifts fixed, the overlaps over the final $300M$ before the SpEC $(2,2)$ peak range from $0.229$ to $0.670$ for $(2,1)$ and from $0.218$ to $0.989$ for $(3,3)$. Thus, substantial and configuration-dependent discrepancies remain near merger. Including this late-time behavior in the phase fit can also degrade the earlier-inspiral alignment, particularly for $(2,1)$.

\section{Discussion}
\label{subsec:waveform_conclusions}

The fifteen new SpEC simulations cover the final 12 to 15 orbits and merger of non-spinning, quasi-circular BHNS binaries. Holding the neutron star equation of state fixed, we varied the component masses to span mass ratios \(2.5\leq q\leq 5.0\) and neutron star tidal deformabilities \(505.2\leq\Lambda_2\leq2552.2\). We concentrated the sampling near the tidal-disruption threshold, where changes in mass ratio or deformability can alter the merger outcome. Four configurations were evolved at three resolutions to estimate numerical uncertainty. These waveforms extend SXS coverage of long, non-spinning BHNS inspirals in this mass-ratio range~\cite{foucartGravitationalWaveformsSpectral2019,foucartHighaccuracyWaveformsBlack2021} and complement the CoRe survey, whose nonprecessing runs focus on the final three to four orbits~\cite{Gonzalez2026}. The longer waveforms allow models to be tested during inspiral and near merger as well as enabling hybridization with inspiral models.

We use our new SpEC waveforms to compare the dominant-mode predictions of four semi-analytical models. Model performance is assessed using the normalized, unweighted time-domain overlap together with phase and amplitude residuals.

Among the four primary models, IMRPhenomNSBH provides the most consistent agreement with the SpEC numerical waveforms according to the normalized, unweighted time-domain overlap used here. It shows the highest time-domain overlap across all fifteen configurations in the dominant-mode comparison and maintains close phase and amplitude agreement with the SpEC waveforms during the full inspiral. Residuals remain small up to merger, even in systems with moderate tidal effects. 

SEOBNRv4\_ROM\_NRTidalv2\_NSBH gives overlaps above $0.98$ for all fifteen configurations, with a mean of $0.988$, although its residuals grow near merger in several cases. In Fig.~\ref{fig:seob_bbh_comparison_500_2p5}, it reproduces the late-time suppression of the SpEC strain amplitude more closely than the vacuum SEOBNRv4 model. IMRPhenomPv2\_NRTidalv2 gives the lowest overlap of the three LALSimulation models in every configuration and shows larger residuals near merger in several cases. TEOBResumS-Dal\'i exceeds the SEOBNRv4 BHNS model's overlap in five configurations. These comparisons apply to the non-spinning, quasi-circular BHNS systems sampled here.

For the four semi-analytical waveform models and the four configurations available at three numerical resolutions, Fig.~\ref{fig:ampphase_multires} compares the model residuals directly with the Lev2--Lev0 and Lev2--Lev1 differences. In all cases, the residual differences between model and NR waveforms exceed the estimated numerical error. The simulations maintain phase uncertainty below 0.15 radians throughout inspiral, so model disagreement is not attributable to numerical noise. This confirms that observed mismatches, even when small, reflect real limitations in the waveform models rather than artifacts of the simulations.

For the individual $(2,1)$ and $(3,3)$ modes, TEOBResumS-Dal\'i gives earlier-inspiral overlaps exceeding $0.9997$ across all fifteen configurations. Agreement deteriorates near merger, with the extent of disagreement depending on the mode and binary configuration. The simulations provide benchmarks for further validation and calibration of higher-mode waveform models.

All NR waveforms terminate shortly after merger, typically within 10 ms. The full-interval overlaps include the available waveform decay, but do not test a long-lived post-merger signal. In BHNS systems, long-lived post-merger gravitational-wave signals are generally absent because the neutron star is either promptly disrupted or swallowed by the black hole.
This is in contrast with BNS mergers, where post-merger oscillations can create larger high-frequency gravitational wave signals~\cite{Prakash:2024gjq}. The inclusion of a more realistic finite-temperature treatment of the equation of state would however be important in order to study the post-merger evolution of the black hole-disk system, as well as mass ejection after merger.

These comparisons provide a detector-independent benchmark of waveform morphology across the simulated parameter space. A detector-noise-weighted mismatch calculation would be required to assess the significance of these differences for gravitational-wave detection or parameter estimation. The NR waveforms presented here provide a high-accuracy reference set for evaluating model performance and guiding future improvements, including surrogate construction and calibration. Comparisons with a vacuum BBH baseline highlight that current BHNS models can capture leading-order finite-size effects, though residual inaccuracies remain near merger. Continued advances in numerical accuracy, waveform modeling, and EOS treatment will be essential for robust parameter estimation and source characterization in upcoming gravitational wave observations.

\section*{Acknowledgments}
We thank Rossella Gamba for helpful discussions about the TEOBResumS-Dal\'i higher modes. T.M.\ and F.F.\ acknowledge support from NASA through Award No.~80NSSC18K0565. F.F.\ also acknowledges support from the U.S. Department of Energy, Office of Science, Office of Nuclear Physics, under Contract No.~DE-SC0020435 and from the National Science Foundation through Grants Nos.~2607246 and 2510568. V.V.\ acknowledges support from NSF Grant No.~PHY-2309301. S.F.\ acknowledges support from NSF Grants Nos.~AST-2407454 and PHY-2608368. This work was partly supported by UMass Dartmouth's Marine and Undersea Technology (MUST) research program funded by the Office of Naval Research (ONR) under Grant No.~N00014-23-1-2141. This work was supported in part by the Sherman Fairchild Foundation; by NSF Grants PHY-2407742, PHY-2308615, PHY-2607486, and OAC-2513338 at Cornell; by NSF Grants PHY-2309211, PHY-2309231, PHY-2607927, and OAC-2513339 at Caltech; and by NASA Award 80NSSC26K0340 at both Cornell and Caltech.
\bibliography{bibliography}

@misc{abacHigherModeNRTidal2025,
  author = {Abac, Adrian and Ramis Vidal, Felip A. and Colleoni, Marta and Puecher, Anna and Gonzalez, Alejandra and Dietrich, Tim},
  title = {Leveraging {NRTidalv3} to develop gravitational waveform models with higher-order modes for binary neutron star systems},
  howpublished = {arXiv:2507.15426v1 [gr-qc]},
  year = {2025},
  url = {https://arxiv.org/abs/2507.15426v1}
}

@article{scheelSXSBBHCatalog2025,
  author = {Scheel, Mark A. and Boyle, Michael and Mitman, Keefe and others},
  title = {The {SXS} Collaboration's third catalog of binary black hole simulations},
  journal = {Classical and Quantum Gravity},
  volume = {42},
  number = {19},
  pages = {195017},
  year = {2025},
  doi = {10.1088/1361-6382/adfd34},
  eprint = {2505.13378},
  archivePrefix = {arXiv},
  primaryClass = {gr-qc}
}

@article{Gonzalez2026,
  author = {Gonzalez, Alejandra and Bernuzzi, Sebastiano and Rashti, Alireza and Brandoli, Francesco and Gamba, Rossella},
  title = {Black-hole--neutron-star mergers: New numerical-relativity simulations and multipolar effective-one-body model with spin precession and eccentricity},
  journal = {Physical Review D},
  volume = {113},
  pages = {124032},
  year = {2026},
  doi = {10.1103/n7hg-cc2l},
  eprint = {2507.00113},
  archivePrefix = {arXiv},
  primaryClass = {gr-qc}
}

@article{Chaurasia2021,
  author = {Chaurasia, Swami Vivekanandji and Dietrich, Tim and Rosswog, Stephan},
  title = {Black hole-neutron star simulations with the BAM code: First tests and simulations},
  journal = {Physical Review D},
  volume = {104},
  pages = {084010},
  year = {2021},
  doi = {10.1103/PhysRevD.104.084010},
  eprint = {2107.08752},
  archivePrefix = {arXiv},
  primaryClass = {gr-qc}
}

@misc{lalsuite,
    author       = "{LIGO Scientific Collaboration}
                    and {Virgo Collaboration}
                    and {KAGRA Collaboration}",
    title        = "{LVK} {A}lgorithm {L}ibrary - {LALS}uite",
    howpublished = "Free software (GPL)",
    doi          = "10.7935/GT1W-FZ16",
    year         = "2018"
}

@article{boheImprovedEffectiveonebodyModel2017,
  title = {Improved Effective-One-Body Model of Spinning, Nonprecessing Binary Black Holes for the Era of Gravitational-Wave Astrophysics with Advanced Detectors},
  author = {Boh{\'e}, Alejandro and Shao, Lijing and Taracchini, Andrea and Buonanno, Alessandra and Babak, Stanislav and Harry, Ian W. and Hinder, Ian and Ossokine, Serguei and P{\"u}rrer, Michael and Raymond, Vivien and Chu, Tony and Fong, Heather and Kumar, Prayush and Pfeiffer, Harald P. and Boyle, Michael and Hemberger, Daniel A. and Kidder, Lawrence E. and Lovelace, Geoffrey and Scheel, Mark A. and Szil{\'a}gyi, B{\'e}la},
  year = {2017},
  month = feb,
  journal = {Physical Review D},
  volume = {95},
  number = {4},
  pages = {044028},
  issn = {2470-0010, 2470-0029},
  doi = {10.1103/PhysRevD.95.044028},
  urldate = {2025-07-06},
  copyright = {http://link.aps.org/licenses/aps-default-license},
  langid = {english}
}

@article{sureshAccurateMonotonicityPreservingSchemes1997,
  title = {Accurate {{Monotonicity-Preserving Schemes}} with {{Runge}}--{{Kutta Time Stepping}}},
  author = {Suresh, A. and Huynh, H.T.},
  year = {1997},
  month = sep,
  journal = {Journal of Computational Physics},
  volume = {136},
  number = {1},
  pages = {83--99},
  issn = {00219991},
  doi = {10.1006/jcph.1997.5745},
  urldate = {2025-07-03},
  copyright = {https://www.elsevier.com/tdm/userlicense/1.0/},
  langid = {english}
}

@article{foucartSmoothEquationsState2019,
  title = {Smooth Equations of State for High-Accuracy Simulations of Neutron Star Binaries},
  author = {Foucart, F. and Duez, M. and Gudinas, A. and H{\'e}bert, F. and Kidder, L. and Pfeiffer, H. and Scheel, M.},
  year = {2019},
  month = nov,
  journal = {Physical Review D},
  volume = {100},
  number = {10},
  pages = {104048},
  issn = {2470-0010, 2470-0029},
  doi = {10.1103/PhysRevD.100.104048},
  urldate = {2025-07-03},
  langid = {english}
}

@article{ahnHybridFluxMethod2019,
  title = {Hybrid {{Flux Method}} in {{Monotonicity}}-{{Preserving Scheme}} for {{Accurate}} and {{Robust Simulation}} in {{Supersonic Flow}}},
  author = {Ahn, Myeong-Hwan and Lee, Duck-Joo},
  editor = {Pizzarelli, Marco},
  year = {2019},
  month = jan,
  journal = {Mathematical Problems in Engineering},
  volume = {2019},
  number = {1},
  pages = {4590956},
  issn = {1024-123X, 1563-5147},
  doi = {10.1155/2019/4590956},
  urldate = {2025-06-30},
  langid = {english}
}

@article{szilagyiKeyElementsRobustness2014,
  title = {Key Elements of Robustness in Binary Black Hole Evolutions Using Spectral Methods},
  author = {Szil{\'a}gyi, B{\'e}la},
  year = {2014},
  month = jun,
  journal = {International Journal of Modern Physics D},
  volume = {23},
  number = {07},
  pages = {1430014},
  issn = {0218-2718, 1793-6594},
  doi = {10.1142/S0218271814300146},
  urldate = {2025-06-24},
  langid = {english}
}

@article{dietrichClosedformTidalApproximants2017,
  title = {Closed-Form Tidal Approximants for Binary Neutron Star Gravitational Waveforms Constructed from High-Resolution Numerical Relativity Simulations},
  author = {Dietrich, Tim and Bernuzzi, Sebastiano and Tichy, Wolfgang},
  year = {2017},
  month = dec,
  journal = {Physical Review D},
  volume = {96},
  number = {12},
  pages = {121501},
  issn = {2470-0010, 2470-0029},
  doi = {10.1103/PhysRevD.96.121501},
  urldate = {2025-06-18},
  copyright = {https://link.aps.org/licenses/aps-default-license},
  langid = {english}
}

@article{dietrichMatterImprintsWaveform2019,
  title = {Matter Imprints in Waveform Models for Neutron Star Binaries: {{Tidal}} and Self-Spin Effects},
  shorttitle = {Matter Imprints in Waveform Models for Neutron Star Binaries},
  author = {Dietrich, Tim and Khan, Sebastian and Dudi, Reetika and Kapadia, Shasvath J. and Kumar, Prayush and Nagar, Alessandro and Ohme, Frank and Pannarale, Francesco and Samajdar, Anuradha and Bernuzzi, Sebastiano and Carullo, Gregorio and Del Pozzo, Walter and Haney, Maria and Markakis, Charalampos and P{\"u}rrer, Michael and Riemenschneider, Gunnar and Setyawati, Yoshinta Eka and Tsang, Ka Wa and Van Den Broeck, Chris},
  year = {2019},
  month = jan,
  journal = {Physical Review D},
  volume = {99},
  number = {2},
  pages = {024029},
  issn = {2470-0010, 2470-0029},
  doi = {10.1103/PhysRevD.99.024029},
  urldate = {2025-06-18},
  langid = {english}
}

@inproceedings{dietrichHighResolutionNumericalRelativity2018,
  title = {High-{{Resolution Numerical Relativity Simulations}} of {{Spinning Binary Neutron Star Mergers}}},
  booktitle = {2018 26th {{Euromicro International Conference}} on {{Parallel}}, {{Distributed}} and {{Network-based Processing}} ({{PDP}})},
  author = {Dietrich, Tim and Bernuzzi, Sebastiano and Bruegmann, Bernd and Tichy, Wolfgang},
  year = {2018},
  month = mar,
  pages = {682--689},
  publisher = {IEEE},
  address = {Cambridge},
  doi = {10.1109/PDP2018.2018.00113},
  urldate = {2025-06-18},
  isbn = {978-1-5386-4975-6}
}

@phdthesis{Prakash:2024gjq,
    author = "Prakash, Aviral",
    title = "{General Relativistic Hydrodynamic Simulations of Neutron Star Mergers: From Quarks to Gravitational Waves}",
    school = "Penn State U., Penn State U.",
    year = "2024"
}

@article{lindblomSpectralRepresentationsNeutronstar2010,
  title = {Spectral Representations of Neutron-Star Equations of State},
  author = {Lindblom, Lee},
  year = {2010},
  month = nov,
  journal = {Physical Review D},
  volume = {82},
  number = {10},
  pages = {103011},
  issn = {1550-7998, 1550-2368},
  doi = {10.1103/PhysRevD.82.103011},
  urldate = {2025-06-16},
  copyright = {http://link.aps.org/licenses/aps-default-license},
  langid = {english}
}

@article{dietrichImprovingNRTidalModel2019,
  title = {Improving the {{NRTidal}} Model for Binary Neutron Star Systems},
  author = {Dietrich, Tim and Samajdar, Anuradha and Khan, Sebastian and {Johnson-McDaniel}, Nathan K. and Dudi, Reetika and Tichy, Wolfgang},
  year = {2019},
  month = aug,
  journal = {Physical Review D},
  volume = {100},
  number = {4},
  pages = {044003},
  issn = {2470-0010, 2470-0029},
  doi = {10.1103/PhysRevD.100.044003},
  urldate = {2025-06-13},
  langid = {english}
}

@article{thompsonModelingGravitationalWave2020,
  title = {Modeling the Gravitational Wave Signature of Neutron Star Black Hole Coalescences},
  author = {Thompson, Jonathan E. and {Fauchon-Jones}, Edward and Khan, Sebastian and Nitoglia, Elisa and Pannarale, Francesco and Dietrich, Tim and Hannam, Mark},
  year = {2020},
  month = jun,
  journal = {Physical Review D},
  volume = {101},
  number = {12},
  pages = {124059},
  issn = {2470-0010, 2470-0029},
  doi = {10.1103/PhysRevD.101.124059},
  urldate = {2025-06-13},
  langid = {english}
}

@article{matasAlignedspinNeutronstarblackholeWaveform2020,
  title = {Aligned-Spin Neutron-Star--Black-Hole Waveform Model Based on the Effective-One-Body Approach and Numerical-Relativity Simulations},
  author = {Matas, Andrew and Dietrich, Tim and Buonanno, Alessandra and Hinderer, Tanja and P{\"u}rrer, Michael and Foucart, Francois and Boyle, Michael and Duez, Matthew D. and Kidder, Lawrence E. and Pfeiffer, Harald P. and Scheel, Mark A.},
  year = {2020},
  month = aug,
  journal = {Physical Review D},
  volume = {102},
  number = {4},
  pages = {043023},
  issn = {2470-0010, 2470-0029},
  doi = {10.1103/PhysRevD.102.043023},
  urldate = {2025-06-13},
  langid = {english}
}

@article{abbottGW170817ObservationGravitational2017,
  title = {{{GW170817}}: {{Observation}} of {{Gravitational Waves}} from a {{Binary Neutron Star Inspiral}}},
  shorttitle = {{{GW170817}}},
  author = {Abbott, B. P. and Abbott, R. and Abbott, T. D. and others},
  year = {2017},
  month = oct,
  journal = {Physical Review Letters},
  volume = {119},
  number = {16},
  pages = {161101},
  issn = {0031-9007, 1079-7114},
  doi = {10.1103/PhysRevLett.119.161101},
  urldate = {2025-04-25},
  copyright = {https://creativecommons.org/licenses/by/4.0/},
  langid = {english}
}

@article{tanakaRADIOACTIVELYPOWEREDEMISSION2013,
  title = {{{RADIOACTIVELY POWERED EMISSION FROM BLACK HOLE-NEUTRON STAR MERGERS}}},
  author = {Tanaka, Masaomi and Hotokezaka, Kenta and Kyutoku, Koutarou and Wanajo, Shinya and Kiuchi, Kenta and Sekiguchi, Yuichiro and Shibata, Masaru},
  year = {2013},
  month = dec,
  journal = {The Astrophysical Journal},
  volume = {780},
  number = {1},
  pages = {31},
  issn = {0004-637X, 1538-4357},
  doi = {10.1088/0004-637X/780/1/31},
  urldate = {2025-06-13},
  copyright = {http://iopscience.iop.org/info/page/text-and-data-mining}
}

@article{radiceHighorderFullyGeneralrelativistic2014,
  title = {High-Order Fully General-Relativistic Hydrodynamics: New Approaches and Tests},
  shorttitle = {High-Order Fully General-Relativistic Hydrodynamics},
  author = {Radice, David and Rezzolla, Luciano and Galeazzi, Filippo},
  year = {2014},
  month = apr,
  journal = {Classical and Quantum Gravity},
  volume = {31},
  number = {7},
  pages = {075012},
  issn = {0264-9381, 1361-6382},
  doi = {10.1088/0264-9381/31/7/075012},
  urldate = {2025-05-30},
  copyright = {http://iopscience.iop.org/info/page/text-and-data-mining}
}

@article{abbottObservationGravitationalWaves2021,
  title = {Observation of {{Gravitational Waves}} from {{Two Neutron Star}}--{{Black Hole Coalescences}}},
  author = {Abbott, R. and Abbott, T. D. and Abraham, S. and others},
  year = {2021},
  month = jul,
  journal = {The Astrophysical Journal Letters},
  volume = {915},
  number = {1},
  pages = {L5},
  issn = {2041-8205, 2041-8213},
  doi = {10.3847/2041-8213/ac082e},
  urldate = {2025-04-22}
}

@article{abbottPropertiesBinaryNeutron2019,
  title = {Properties of the {{Binary Neutron Star Merger GW170817}}},
  author = {Abbott, B. P. and Abbott, R. and Abbott, T. D. and others},
  year = {2019},
  month = jan,
  journal = {Physical Review X},
  volume = {9},
  number = {1},
  pages = {011001},
  issn = {2160-3308},
  doi = {10.1103/PhysRevX.9.011001},
  urldate = {2025-04-22},
  langid = {english}
}

@article{boyleExtrapolatingGravitationalwaveData2009,
  title = {Extrapolating Gravitational-Wave Data from Numerical Simulations},
  author = {Boyle, Michael and Mrou{\'e}, Abdul H.},
  year = {2009},
  month = dec,
  journal = {Physical Review D},
  volume = {80},
  number = {12},
  publisher = {American Physical Society (APS)},
  doi = {10.1103/physrevd.80.124045}
}

@article{buonannoReducingOrbitalEccentricity2011,
  title = {Reducing Orbital Eccentricity of Precessing Black-Hole Binaries},
  author = {Buonanno, Alessandra and Kidder, Lawrence E. and Mrou{\'e}, Abdul H. and Pfeiffer, Harald P. and Taracchini, Andrea},
  year = {2011},
  month = may,
  journal = {Physical Review D},
  volume = {83},
  number = {10},
  publisher = {American Physical Society (APS)},
  issn = {1550-2368},
  doi = {10.1103/physrevd.83.104034}
}

@article{eastMultimessengerSignalsBlack2021,
  title = {Multimessenger {{Signals}} from {{Black Hole}}--{{Neutron Star Mergers}} without {{Significant Tidal Disruption}}},
  author = {East, William E. and Lehner, Luis and Liebling, Steven L. and Palenzuela, Carlos},
  year = {2021},
  month = may,
  journal = {The Astrophysical Journal Letters},
  volume = {912},
  number = {1},
  pages = {L18},
  publisher = {American Astronomical Society},
  issn = {2041-8213},
  doi = {10.3847/2041-8213/abf566}
}

@article{fieldFastPredictionEvaluation2014,
  title = {Fast {{Prediction}} and {{Evaluation}} of {{Gravitational Waveforms Using Surrogate Models}}},
  author = {Field, Scott E. and Galley, Chad R. and Hesthaven, Jan S. and Kaye, Jason and Tiglio, Manuel},
  year = {2014},
  month = jul,
  journal = {Physical Review X},
  volume = {4},
  number = {3},
  publisher = {American Physical Society (APS)},
  doi = {10.1103/physrevx.4.031006}
}

@article{foucartBlackHoleneutronStar2013,
  title = {Black Hole-Neutron Star Mergers at Realistic Mass Ratios: {{Equation}} of State and Spin Orientation Effects},
  author = {Foucart, F. and Deaton, M. B. and Duez, M. D. and Kidder, L. E. and MacDonald, I. and Ott, C. D. and Pfeiffer, H. P. and Scheel, M. A. and Szil{\'a}gyi, B. and Teukolsky, S. A.},
  year = {2013},
  month = mar,
  journal = {prd},
  volume = {87},
  pages = {084006}
}

@article{Knight:2023kqw,
    author = "Knight, Alexander and Foucart, Francois and Duez, Matthew D. and Boyle, Mike and Kidder, Lawrence E. and Pfeiffer, Harald P. and Scheel, Mark A.",
    title = "{Gravitational waves from binary neutron star mergers with a spectral equation of state}",
    eprint = "2307.03250",
    archivePrefix = "arXiv",
    primaryClass = "astro-ph.HE",
    doi = "10.1103/PhysRevD.110.023034",
    journal = "Phys. Rev. D",
    volume = "110",
    number = "2",
    pages = "023034",
    year = "2024"
}

@article{foucartGravitationalWaveformsSpectral2019,
  title = {Gravitational Waveforms from Spectral {{Einstein}} Code Simulations: {{Neutron}} Star-Neutron Star and Low-Mass Black Hole-Neutron Star Binaries},
  author = {Foucart, F. and Duez, M. D. and Hinderer, T. and Caro, J. and Williamson, Andrew R. and Boyle, M. and Buonanno, A. and Haas, R. and Hemberger, D. A. and Kidder, L. E. and Pfeiffer, H. P. and Scheel, M. A.},
  year = {2019},
  month = feb,
  journal = {Physical Review D},
  volume = {99},
  number = {4},
  publisher = {American Physical Society (APS)},
  issn = {2470-0029},
  doi = {10.1103/physrevd.99.044008}
}

@article{foucartHighaccuracyWaveformsBlack2021,
  title = {High-Accuracy Waveforms for Black Hole-Neutron Star Systems with Spinning Black Holes},
  author = {Foucart, Francois and Chernoglazov, Alexander and Boyle, Michael and Hinderer, Tanja and Miller, Max and Moxon, Jordan and Scheel, Mark A. and Deppe, Nils and Duez, Matthew D. and {bert}, Francois H{\'e} and Kidder, Lawrence E. and Throwe, William and Pfeiffer, Harald P.},
  year = {2021},
  month = mar,
  journal = {Physical Review D},
  volume = {103},
  number = {6},
  publisher = {American Physical Society (APS)},
  doi = {10.1103/physrevd.103.064007}
}

@article{lackeyExtractingEquationState2014,
  title = {Extracting Equation of State Parameters from Black Hole-Neutron Star Mergers: {{Aligned-spin}} Black Holes and a Preliminary Waveform Model},
  author = {Lackey, Benjamin D. and Kyutoku, Koutarou and Shibata, Masaru and Brady, Patrick R. and Friedman, John L.},
  year = {2014},
  month = feb,
  journal = {Physical Review D},
  volume = {89},
  number = {4},
  publisher = {American Physical Society (APS)},
  doi = {10.1103/physrevd.89.043009}
}
\bibliographystyle{ieeetr}

\end{document}